\documentclass[lettersize,journal]{IEEEtran}
\usepackage{amsmath,amsfonts}
\usepackage{algorithmic}
\usepackage{algorithm}
\usepackage{array}
\usepackage[caption=false,font=normalsize,labelfont=sf,textfont=sf]{subfig}
\usepackage{textcomp}
\usepackage{stfloats}
\usepackage{url}
\usepackage{verbatim}
\usepackage{booktabs}
\usepackage{tabularx}
\usepackage{graphicx}
\usepackage{multirow}
\usepackage{cite}
\usepackage{url}

\makeatletter
\renewcommand{\paragraph}{%
	\@startsection{paragraph}{4}{0pt}%
	{0ex plus 0.1ex minus 0.1ex}{0ex}%
	{\normalfont\normalsize\bfseries\def\@IEEEsectpunct{.\ }}%
}

\makeatother

\newcolumntype{Y}{>{\raggedright\arraybackslash}X}

\begin{document}

\title{Benchmarking Hybrid Signatures: Resource Costs, Security Applicability, and Deployment Trade-offs}


    \author{Mengqi~Feng, Runze~Zhao, Fanqi~Kong, 
		Zhaoxuan~Li, \IEEEmembership{Member,~IEEE},  Ziming~Zhao, \IEEEmembership{Member,~IEEE}\\
		\IEEEcompsocitemizethanks{%
			\IEEEcompsocthanksitem M. Feng, F. Kong, Z. Zhao are with Zhejiang University, Hangzhou, China (e-mail: fengmqi02@163.com, \{fanqikong, zhaoziming\}@zju.edu.cn).
			\IEEEcompsocthanksitem R. Zhao is with Information Engineering University, Henan, China (e-mail: zhaorz2002@163.com).
			\IEEEcompsocthanksitem Z. Li is with the State Key Laboratory of Cyberspace Security Defense, IIE, CAS, Beijing, China (e-mail: lizhaoxuan@iie.ac.cn).}}
	
	\markboth{IEEE Journal.~Vol.~xx, No.~xx, December~2026}%
	{Feng \MakeLowercase{\textit{et al.}}: Resource Costs, Security Applicability, and Deployment Trade-offs}


\maketitle

\begin{abstract}
		A sufficiently powerful quantum computer would undermine the
		assumptions behind widely deployed RSA and elliptic-curve signatures,
		motivating a transition to post-quantum authentication. Hybrid
		signatures support this transition by combining traditional and
		post-quantum components. The way they are combined affects both
		the security guarantees and the cost of signing and verification.
		We benchmark 19 configurations of concatenation, nesting, and fusion
		across six component pairings and five message lengths. We measure
		CPU time and encoded lengths and compare the requirements of five
		deployment cases with the guarantees of the tested constructions.
		Averaged over the five message lengths, strong nesting had a higher
		combined CPU cost than concatenation in all six pairings, with the
		same encoded key and signature lengths. Fusion shortened signatures
		by 32~bytes in four pairings, and its timing depended on how the
		components were bound and what input each processed. The case
		analysis shows how the security requirements change when a deployment
		authorizes a distinct signed object, shares a component key, or
		retains a legacy verification path.
	\end{abstract}
	
	
	\section{Introduction}
	\label{sec:introduction}
	
	Digital signatures authenticate software, documents, and protocol
	messages. Many deployed systems use RSA or elliptic-curve signatures,
	which rely on the hardness of factoring and computing discrete
	logarithms, respectively. A sufficiently powerful quantum computer
	could solve both problems in polynomial time using Shor's
	algorithms~\cite{shor1997polynomial}. NIST has standardized ML-DSA,
	a lattice-based signature scheme, and published guidance on the
	transition to post-quantum (PQ) cryptography~\cite{fips204,nistir8547}.
	Anthropic used an internal Claude model to find a quantum algorithm
	for certain module-lattice problems. At fixed module rank, the
	algorithm runs in quasi-polynomial time in the ring
	degree~\cite{anthropic2026galactic}. The Cryptography Incident Review
	Group estimated that, at standardized ML-DSA parameters, the algorithm
	would require far more computation than the best previously known
	attacks~\cite{cirg2026lattices}. The Cryptography Incident Review Group estimated that, at standardized
	ML-DSA parameters, the algorithm would require far more computation
	than the best previously known attacks. The group recommended
	continuing the transition to PQ cryptography, warning that delays
	would prolong reliance on quantum-vulnerable algorithms~\cite{cirg2026lattices}.
	An attacker could record traffic protected by quantum-vulnerable
	encryption today and decrypt it once a sufficiently powerful quantum
	computer becomes available~\cite{nistir8547}. Issuers and verifiers
	also need time to migrate to PQ signatures. Some deployments must
	add PQ authentication before they can retire traditional signature
	algorithms~\cite{nistir8547}.
	
\begin{figure*}[!t]
		\centering
		\includegraphics[width=\textwidth]{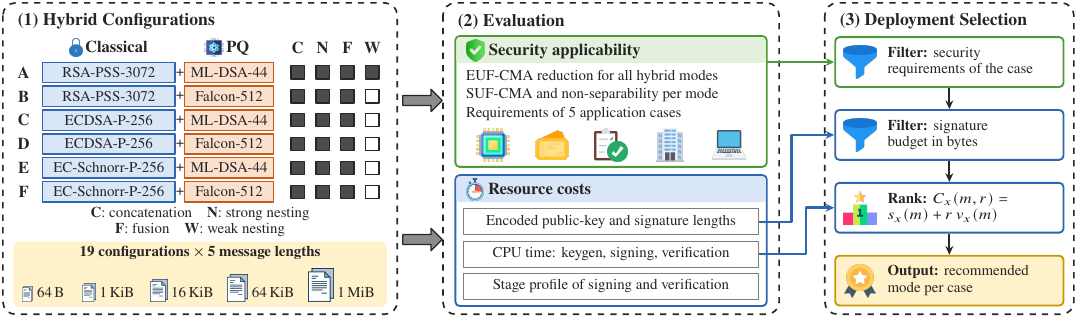}
		\caption{HS-Benchmark framework for evaluating hybrid signature
configurations and selecting suitable modes under different
security requirements and resource constraints.}
		\label{fig:benchmark-framework}
	\end{figure*}

	A hybrid signature combines a traditional signature component with a
	post-quantum component. A suitable combiner can preserve unforgeability
	when at least one component remains secure in the relevant adversary
	and oracle model~\cite{bindel2017transitioning}. This lets a deployment
	add post-quantum protection while retaining an established algorithm.
	RFCs~10073 and~10082 specify how to use Composite ML-DSA in X.509
	and the Cryptographic Message Syntax (CMS),
	respectively~\cite{rfc10073,rfc10082}.
	In OpenPGP, the ML-DSA and EdDSA components sign a common digest
	independently, and the verifier checks both
	signatures~\cite{rfc9980}. This is concatenation. In strong
	nesting, the outer signer covers the message and inner signature.
	Fusion couples the component computations, for instance by sharing
	a value used during signing~\cite{bindel2017transitioning,kwon2024compact}.
	Figure~\ref{fig:benchmark-framework} shows how we use resource
	measurements and security analysis to compare these modes.
	
	Which guarantees a deployment needs depends on what its verifiers
	accept. During staged document approval, an organization may retain
	a traditional key across its standalone and hybrid signing paths.
	The security analysis must account for access to both signers and
	for which approvals each workflow
	accepts~\cite{rfc9955,devevey2026compact}. RFC~9794 distinguishes
	hybrid authentication from interoperability with peers that
	support only one component~\cite{rfc9794}. In mixed-version
	distribution, older clients must be able to authenticate the same
	release through their existing verifier. M\"uller and Oupick\'y
	show how this kind of compatibility requirement affects the choice
	of signature format in XML and SAML~\cite{muller2024postquantum}.
	
	The object being authorized matters as well. In The Update Framework,
	for example, the targets role signs metadata listing the available
	files, while the timestamp role attests to the freshness of the
	repository metadata~\cite{samuel2010survivable}.
	When a verifier authorizes only the message contents, another valid
	signature on the same contents grants no new authority. A service
	that redeems each distinct message--signature pair as a single-use
	permit must also
	rule out new valid pairs on a previously signed job description.
	That requirement calls for strong unforgeability, with replay
	handled by the service's redemption
	state~\cite{boneh2006strongsigs,janneck2026bird}.
	
	These applications also put different weight on signing,
	verification, and signature size. Studies have examined verification
	on constrained devices during software
	updates~\cite{banegas2022software}, transmission and verification
	costs in vehicle broadcasts~\cite{twardokus2024v2v}, and the
	effect of signature and certificate sizes on TLS
	authentication~\cite{sikeridis2020postquantum}. In group messaging,
	the choice of authentication mechanism can change both the
	per-message overhead and the guarantee delivered to
	receivers~\cite{hashimoto2025mls}. Even within a signature scheme,
	key preparation, the signing interface, and message length can
	change what a timing result
	captures~\cite{ducas2022hawk,riou2026apples}.
	
	Published combiner analyses establish guarantees for particular
	signing and verification interfaces~\cite{bindel2017transitioning,janneck2026bird,devevey2026compact}.
	Performance measurements also depend on the construction being
	measured. Strong nesting passes the inner signature to the outer
	signer along with the message. A fused construction can hash the
	message together with a commitment before calling the post-quantum
	signer~\cite{devevey2026compact}. These choices change both the inputs
	to the component calls and the work needed to construct them. We
	compare modes within the same component pairing, on the same key sets
	and at the same message length, and time the complete signing and
	verification calls. A separate instrumented run measures where each
	operation spends its CPU time.
	
	Deployment decisions also depend on how often each operation runs.
	A firmware publisher can sign a manifest once, and each receiving
	device verifies its own copy. Separate signing and verification
	measurements let us assess the combined CPU cost as the number of
	receivers changes. Before comparing that cost or applying a signature
	budget, we check which constructions meet the security requirements
	of the deployment's signing and verification interfaces. The study
	addresses the following three questions.
	
	\begin{enumerate}
		\item \textbf{Resource costs.}
		We benchmark 19 configurations across six component pairings and
		five message lengths, measuring CPU time and encoded lengths.
		Separate stage measurements show how signing and verification
		costs change with the way a construction binds its two signature components
		(Sec.~\ref{sec:rq1}).
		
		\item \textbf{Security applicability.}
		We derive the signature requirements of five application cases
		from their acceptance rules and signing interfaces. A common
		EUF-CMA reduction relates the hybrid-only configurations to
		their component assumptions. We use construction-specific
		guarantees to assess the additional requirements of the
		application cases (Sec.~\ref{sec:rq2}).
		
		\item \textbf{Deployment selection.}
		We compare the modes that meet an application's security requirements against its signature size budget and its expected signing and verification workload. (Sec.~\ref{sec:rq3}).
	\end{enumerate}
	
	\paragraph*{Paper organization}
	Section~\ref{sec:background-related} reviews prior work and defines the security properties. Section~\ref{sec:taxonomy} classifies hybrid signature constructions by how they combine the components. Sections~\ref{sec:scope} and~\ref{sec:methodology} specify the configurations, application cases, and threat models, and describe the benchmark and implementation checks. Sections~\ref{sec:rq1}--\ref{sec:rq3} report the measured costs, relate construction guarantees to application requirements, and compare modes under deployment constraints. Section~\ref{sec:discussion} discusses the limits of these results and concludes. Appendices~\ref{app:security-evidence} and~\ref{app:security-assumptions} give the security evidence for the tested configurations and define the assumptions used by the proofs. Appendix~\ref{app:detailed-measurements} lists the CPU measurements for all configurations.
	
	\section{Background and Related Work}
	\label{sec:background-related}
	\subsection{Related Work}
	\label{sec:related-work}
	
	Herzberg proves robustness for the copy combiner, which concatenates
signatures on the same message~\cite{herzberg2009folklore}.
Bindel et~al. give unforgeability conditions for concatenation and
nesting~\cite{bindel2017transitioning}. Fischlin et~al. consider both
for smart-card authentication~\cite{fischlin2023eac}.
Bindel and Hale explore internal coupling for
non-separability~\cite{bindel2023note}.

Kwon et~al. derive Falcon's salt from an ECDSA signature field to
save space while keeping both signatures recoverable. They analyze
EUF-CMA security~\cite{kwon2024compact}.
Janneck's Bird of Prey (BoP) uses the PQ signer as a black box
and preserves strong unforgeability under construction-specific
assumptions.
Janneck reports signature sizes and concrete security bounds~\cite{janneck2026bird}.
Devevey et~al. analyze unforgeability when hybrid and standalone
signers share keys. Their Silithium construction combines the identification
schemes underlying EC-Schnorr and ML-DSA. They report signature
sizes and provide an OpenSSL prototype~\cite{devevey2026compact}.

Protocols may require binding properties beyond
unforgeability~\cite{jackson2019seems,struck2026framework}.
BUFF addresses exclusive ownership~\cite{pornin2005exclusive}
and message binding~\cite{cremers2021buff}. Meyer et~al. tighten
exclusive ownership bounds for ML-DSA~\cite{meyer2025ownership}.
In Falcon, hashing the public key with the message and nonce
strengthens binding without increasing signature size~\cite{duzlu2025falcon}.
Don et~al. show limits of the original non-resignability
notion~\cite{don2024insecurity} and prove weaker forms for unsalted
BUFF in the random-oracle model~\cite{don2024hide}. Sandwich BUFF
adapts the transform to iterative hashes~\cite{fehr2025sandwich}.

PQ signature timings depend on the implementation~\cite{thabet2026pki}
and message length~\cite{raavi2025security}. AVX2 accelerates
Dilithium~\cite{ducas2018dilithium} and ARMv8 NEON accelerates
Falcon~\cite{nguyen2023falcon}. Implementations of both schemes can trade
memory for signing speed~\cite{greconici2021compact,pornin2019falcon}.
Computing a short message representative outside the signing module
reduces input traffic~\cite{strenzke2026scaling}.

Ghinea et~al. test ECDSA--Dilithium on an nRF52840 security
key~\cite{ghinea2023hardware}. HY-HASES combines strong nesting
with sequential aggregation on commodity hardware and an 8-bit AVR~\cite{nouma2024hyhases}.
Strong nesting also appears in self-sovereign
identity~\cite{hietaaho2025hybrid}. Implementations for signed
PDFs~\cite{doynov2026pades} and Hyperledger
Fabric~\cite{ouadrassi2026fabric} add ML-DSA-65 while retaining
ECDSA verification.

RFC~10073 specifies Composite ML-DSA encodings and key-use
restrictions for X.509, targeting EUF-CMA~\cite{rfc10073}.
Lee et~al. test whether validators check both signatures in hybrid
certificates~\cite{lee2026beyond}. TLS~1.3 binds authentication to
the handshake transcript through
CertificateVerify~\cite{rfc8446}.
PQ TLS studies examine network delay and packet
loss~\cite{paquin2020benchmarking,sosnowski2023performance},
hybrid handshake traffic and connection rates~\cite{montenegro2026tls},
intermediate certificate suppression~\cite{sikeridis2022suppression},
and precomputation to reduce latency~\cite{ma2026looma}.
DNSSEC studies assess size constraints~\cite{muller2020retrofitting}
and signing and validation costs~\cite{schutijser2025dnssec}.
Switching from padded to compressed Falcon signatures barely changes
the fraction of DNSSEC responses that fit within the maximum
transmission unit~\cite{fabrizio2025dnssec}.
In desktop and Raspberry Pi benchmarks, Kwon et~al. estimate
concatenation time by summing component times~\cite{kwon2024compact}.

However, existing evaluations provide limited guidance on how to choose among hybrid signature modes for a given deployment. Summing component times overlooks the work
required to prepare component inputs and to encode or
parse the hybrid signature. We compare modes within each
component pairing by timing complete signing and
verification calls using the same key sets and message
lengths. For each of five deployment scenarios, we first
identify the constructions that meet its security
requirements. We then recommend a mode based on the
signature size budget and the combined CPU cost of signing
and verification under the expected workload.
	
	\subsection{Security Definitions and Deployment Conditions}
	\label{sec:security-definitions}
	
	Let $\Sigma_X=(\mathsf{KeyGen}_X,\mathsf{Sign}_X,\mathsf{Verify}_X)$,
	where $X\in\{C,Q,H\}$ denotes the classical component, the PQ component,
	or the hybrid. We write
	$V_X(pk,m,\sigma)=\mathsf{Verify}_X(pk,m,\sigma)$ and suppress $X$ when the
	scheme is fixed. The challenger generates keys at security parameter
	$\lambda$ except in games that let the adversary choose keys. A signing
	oracle $\mathcal O_X$ returns $\mathsf{Sign}_X(sk_X,m)$ and records the
	returned pair $(m,\sigma)$ in $\mathcal L_X$. The set $\pi_m(\mathcal L_X)$ contains the queried messages. For a
	computational experiment $G$ we write
	$\operatorname{Adv}_{G}(\mathcal A)=\Pr[G(\mathcal A)=1]$.
	Security means that this probability is negligible in $\lambda$
	for every efficient adversary in the specified model.
	
	\paragraph{Existential and strong unforgeability}
	The challenger gives the honest public key $pk_X$ to an adversary with
	adaptive access to $\mathcal O_X$. It outputs $(m^*,\sigma^*)$ and wins under the corresponding
	predicate~\cite{bindel2017transitioning}.
	\begin{align}
		\mathrm{EUF\text{-}CMA}:\quad
		&V_X(pk_X,m^*,\sigma^*)=1
		\ \land\ m^*\notin\pi_m(\mathcal L_X),
		\label{eq:formal-euf}\\
		\mathrm{SUF\text{-}CMA}:\quad
		&V_X(pk_X,m^*,\sigma^*)=1
		\ \land\ (m^*,\sigma^*)\notin\mathcal L_X.
		\label{eq:formal-suf}
	\end{align}
	The EUF experiment follows the classical adaptive chosen-message notion
	of Goldwasser et al.~\cite{goldwasser1988digital}. The SUF experiment
	uses the pair-freshness condition of Boneh et
	al.~\cite{boneh2006strongsigs}. Eq.~
	\eqref{eq:formal-euf}--Eq.~\eqref{eq:formal-suf} use classical signing
	queries. The adversary can still be classical or quantum, as specified
	by the theorem. In the random-oracle model (ROM) the adversary accesses
	a uniformly sampled public function $h$ through classical queries. In
	the quantum random-oracle model (QROM) it can query the unitary
	$|x,y\rangle\mapsto |x,y\oplus h(x)\rangle$ in
	superposition~\cite{boneh2011random}. Signing oracle access is
	a separate parameter~\cite{bindel2017transitioning}.
	Boneh and Zhandry study a stronger access model in which the
	adversary can query the signer on a superposition of
	messages~\cite{boneh2013secure}.
	
	\paragraph{Preservation under component failure}
	Let $P$ denote EUF-CMA or SUF-CMA. For a fixed adversary model, key
	generation rule, and treatment of the failed component, let $G_i(P)$
	state that component $i$ satisfies $P$ in its specified component
	model, and let $G_H(P)$ state that the hybrid satisfies $P$.
	Either-component preservation requires
	\begin{equation}
		\bigl(G_C(P)\lor G_Q(P)\bigr)\Longrightarrow G_H(P).
		\label{eq:formal-preservation}
	\end{equation}
	The disjunction in Eq.~\eqref{eq:formal-preservation} requires the
	implication for each choice of secure component, as in the
	hybrid-unforgeability criterion of
	RFC~9955~\cite{rfc9955}.
	Section~\ref{sec:mode-unforgeability} gives the reductions and
	Appendix~\ref{app:security-evidence} records the conditions for
	the tested configurations.
	
	\paragraph{Weak and strong non-separability}
	Fix a target $i\in\{C,Q\}$. The challenger generates a hybrid key pair
	and supplies the hybrid public key to the adversary. The corresponding
	standalone public key $pk_i$ is obtained by the combiner's public-key
	extraction algorithm. The adversary queries $\mathcal O_H$ and returns
	an arbitrary $(m^*,\sigma^*)$ for the target component. A recognizer
	$R_i$ marks messages carrying evidence of the hybrid domain. The
	winning predicates are
	\begin{align}
		\mathrm{WNS}_i:\quad&
		V_i(pk_i,m^*,\sigma^*)=1\ \land\ R_i(m^*)=0,
		\label{eq:formal-wns}\\
		\mathrm{SNS}_i:\quad&
		V_i(pk_i,m^*,\sigma^*)=1.
		\label{eq:formal-sns}
	\end{align}
	The recognizer is part of the weak experiment and must be specified
	with the claim. A recognizer that marks every message makes the weak
	experiment vacuous. The strong experiment counts valid pairs on any
	message, including recognizable messages. Bidirectional SNS requires
	$\mathrm{SNS}_C\land\mathrm{SNS}_Q$. These are the games of
	Janneck~\cite{janneck2026bird}, building on
	the earlier recognizer-based notion~\cite{bindel2017transitioning}
	and the WNS/SNS distinction~\cite{rfc9955}.
	
	\paragraph{Hybrid unforgeability with shared keys}
	The challenger generates honest component key pairs, derives the hybrid
	key pair from them, and gives the public keys to the adversary. It can
	query $\mathcal O_H,\mathcal O_C,\mathcal O_Q$ under the shared keys.
	Fix the target $X\in\{H,C,Q\}$. The winning predicates are
	\begin{align}
		\mathrm{H\text{-}EU\text{-}CMA}^{X}:\quad&
		V_X(pk_X,m^*,\sigma^*)=1,\quad
		m^*\notin\pi_m(\mathcal L_X),\label{eq:formal-heu}\\
		\mathrm{sH\text{-}EU\text{-}CMA}^{X}:\quad&
		V_X(pk_X,m^*,\sigma^*)=1,\quad
		(m^*,\sigma^*)\notin\mathcal L_X.\label{eq:formal-sheu}
	\end{align}
	Both conditions in a row must hold. A query to another interface,
	including on $m^*$, leaves the target log $\mathcal L_X$ unchanged. This is the model
	of Devevey et al., with $C,Q$ standing for their indices
	$1,2$~\cite{devevey2026compact}.
	
	\paragraph{Full verification}
	Let $b_C(x)$ and $b_Q(x)$ denote the outcomes of the two required
	component checks on input $x$, where these outcomes are exposed by the
	construction. Full verification requires
	\[
	\mathsf{Accept}_H(x)=1\quad\Longrightarrow\quad b_C(x)=b_Q(x)=1.
	\]
	For fused constructions the verifier can instead establish both
	conditions through a joint check.
	
	
	\section{Taxonomy of Hybrid Signature Constructions}
	\label{sec:taxonomy}
	
\begin{figure*}[!t]
		\centering
		\includegraphics[width=\textwidth]{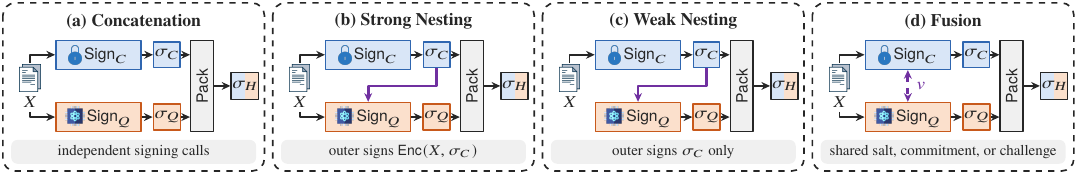}
		\caption{Signing dependencies of the tested hybrid modes. $X$ is the
			message representative. Nesting is shown in the tested direction
			$C\rightarrow Q$, and $v$ denotes the internal value that couples
			the components in fusion.}
		\label{fig:hybrid-modes}
	\end{figure*}

	The three patterns differ in where the component computations become
	dependent. Concatenation combines independently generated signatures;
	nesting passes a complete signature to another signing algorithm; fusion
	links component computations through internal values such as salts,
	commitments, or challenges. We refine these patterns by their input
	bindings and computational dependencies.
	Figure~\ref{fig:hybrid-modes} contrasts the signing dependencies of the
	modes tested in this study.
	
	Let $C$ and $Q$ denote the classical and post-quantum components, with key
	pairs $(sk_i,pk_i)$ for $i\in\{C,Q\}$. We write $M$ for the application
	message and $\mathsf{Enc}$ for an unambiguous encoding of its arguments.
	A binding record $B$ may contain a suite identifier, the component public
	keys, and an application context. Its contents are fixed by each concrete
	construction. In the schematic equations below, $\mathsf{Sign}_i(Y)$
	abbreviates $\mathsf{Sign}_i(sk_i,Y)$; fixed domain tags and wire encodings
	are omitted where they do not affect the displayed dependency.
	We write $pk_H=(pk_C,pk_Q)$ for the hybrid public key and
	$\mathsf{Pack}$ for an unambiguous signature encoding.
	Every verifier first unpacks $\sigma_H$ and rejects malformed encodings
	or out-of-domain values before evaluating the equations below.
	
	\subsection{Concatenation}
	\label{sec:taxonomy-concat}
	
	In concatenation, each component signs a message representative $X_i$
	derived from the application message and public binding information:
	\begin{equation}
		\begin{aligned}
			X_i &= \mathcal{P}_i(B,M),\quad i\in\{C,Q\},\\
			\sigma_C &\leftarrow \mathsf{Sign}_C(X_C),\\
			\sigma_Q &\leftarrow \mathsf{Sign}_Q(X_Q),\\
			\sigma_H &= \mathsf{Pack}(\sigma_C,\sigma_Q).
		\end{aligned}
		\label{eq:taxonomy-concat}
	\end{equation}
	Neither signing call uses the other component's signature or internal
	signing state. Here $\mathcal{P}_i$ is the prescribed public preprocessing
	for component $i$. After unpacking $\sigma_H$ and recomputing both
	representatives, verification is
	\begin{equation}
		\begin{aligned}
			b_C &= \mathsf{Verify}_C(pk_C,X_C,\sigma_C),\\
			b_Q &= \mathsf{Verify}_Q(pk_Q,X_Q,\sigma_Q),\\
			\mathsf{Verify}_H(pk_H,M,\sigma_H) &= b_C\land b_Q.
		\end{aligned}
		\label{eq:taxonomy-concat-verify}
	\end{equation}
	The direct construction has $X_C=X_Q=M$~\cite{bindel2017transitioning}.
	
	Input binding admits several choices. Both components can sign a common
	record $X_C=X_Q=\mathsf{Enc}(B,M)$. A construction can instead use a shared
	message prehash, giving
	$X_C=X_Q=\mathsf{Enc}(B,\mathsf{PH}(M))$. Component-specific domain labels
	$D_C$ and $D_Q$ give representatives
	$X_i=\mathsf{Enc}(D_i,B,\mathcal{P}(M))$, where $\mathcal{P}$ is the
	prescribed message-processing function. These choices can coexist: a
	component-specific label can accompany both a shared prehash and public-key
	binding. The native context and prehash interfaces of each component must
	also match the chosen representative.
	
	The output may be a fixed-length concatenation, a length-delimited pair,
	or a structured container such as an ASN.1 value. Provided that parsing is
	unambiguous, a container change alone leaves the signing dependencies
	unchanged. A field included in the signed representative can affect the
	security analysis; placing that field only in an unsigned container does
	not create the same binding. Common preprocessing therefore remains
	compatible with concatenation when the component signing computations
	remain independent.
	
	\subsection{Nesting}
	
	For ordered components $(i,j)$, nesting signs the prescribed
	message representative $X$ and then signs an outer input $Y$:
	\begin{equation}
		\begin{aligned}
			\sigma_i &\leftarrow \mathsf{Sign}_i(X),\\
			Y_{\mathrm{weak}} &= \sigma_i,\\
			Y_{\mathrm{strong}} &= \mathsf{Enc}(X,\sigma_i),\\
			\sigma_j &\leftarrow \mathsf{Sign}_j(Y),\\
			\sigma_H &= \mathsf{Pack}(\sigma_i,\sigma_j).
		\end{aligned}
		\label{eq:taxonomy-nesting}
	\end{equation}
	According to Bindel et al.~\cite{bindel2017transitioning}, weak nesting covers only the inner signature; strong nesting covers both
	the message representative and the inner signature. The two directions
	$(C,Q)$ and $(Q,C)$ yield the four combinations in
	Table~\ref{tab:nesting-refinements}.
	After unpacking $\sigma_H$, verification recomputes $X$ and the selected
	outer input $Y$, then evaluates
	\begin{equation}
		\begin{aligned}
			b_i &= \mathsf{Verify}_i(pk_i,X,\sigma_i),\\
			b_j &= \mathsf{Verify}_j(pk_j,Y,\sigma_j),\\
			\mathsf{Verify}_H(pk_H,M,\sigma_H) &= b_i\land b_j.
		\end{aligned}
		\label{eq:taxonomy-nesting-verify}
	\end{equation}
	
	\begin{table}[t]
		\caption{Nesting direction and outer-signature coverage. The inner
			component signs $X$ in every row.}
		\label{tab:nesting-refinements}
		\centering
		\small
		\begin{tabularx}{0.7\columnwidth}{@{}llY@{}}
			\toprule
			Coverage & Inner $\rightarrow$ outer & Outer input \\
			\midrule
			Weak & $C\rightarrow Q$ & $\sigma_C$ \\
			Weak & $Q\rightarrow C$ & $\sigma_Q$ \\
			Strong & $C\rightarrow Q$ & $\mathsf{Enc}(X,\sigma_C)$ \\
			Strong & $Q\rightarrow C$ & $\mathsf{Enc}(X,\sigma_Q)$ \\
			\bottomrule
		\end{tabularx}
	\end{table}
	
	The outer signer waits for the inner signature. The verifier can
	construct both inputs from the message and signatures and run
	the checks independently. Variants that hash those inputs or
	bind the suite, public keys, or context at different layers
	require corresponding preprocessing assumptions.
	
	\subsection{Fusion}
	\label{sec:taxonomy-fusion}
	
	\begin{table*}[t]
		\caption{Fusion mechanisms and required component access.}
		\label{tab:fusion-mechanisms}
		\centering
		\begingroup
		\small
		\setlength{\tabcolsep}{5pt}
		\renewcommand{\arraystretch}{1.0}
		\begin{tabularx}{0.9\textwidth}{@{}>{\raggedright\arraybackslash}p{0.205\textwidth}>{\raggedright\arraybackslash}p{0.12\textwidth}>{\raggedright\arraybackslash}p{0.225\textwidth}Y@{}}
			\toprule
			\textbf{Mechanism} & \textbf{Construction} & \textbf{Coupling relation} &
			\textbf{Required access} \\
			\midrule
			Public-field reconstruction &
			Kwon et al.~\cite{kwon2024compact} &
			$r=r_E\parallel\tau;\quad r_F=f(r)$ &
			C: read public ECDSA $r_E$.\newline
			Q: Falcon signing with salt $r_F$. \\
			\midrule
			Salt-mediated input binding &
			BoP-3~\cite{janneck2026bird} &
			$r\to I_Q;\quad(\sigma_Q,r)\to I_C$;\newline
			$\mathrm{salt}_C=r$ &
			C: chosen-salt signing; public salt extraction.\newline
			Q: standard sign/verify. \\
			\midrule
			\multirow[t]{2}{0.205\textwidth}{\raggedright Commitment and challenge coupling} &
			BoP-2~\cite{janneck2026bird} &
			\emph{Full-signature hash:}\newline
			$R\to I_Q;\quad c=H_2(\sigma_Q)$ &
			C: commitment, response, recovery.\newline
			Q: standard sign/verify. \\
			\cmidrule(l){2-4}
			& Silithium~\cite{devevey2026compact} &
			\emph{Encoded-challenge reuse:}\newline
			$R\to\mu;\quad e=\mathsf{Int}(\widetilde c)\bmod n$ &
			C: EC scalar/point operations.\newline
			Q: set $tr$, read $\widetilde c$; external-$\mu$ sign/verify. \\
			\bottomrule
		\end{tabularx}
		\endgroup
	\end{table*}
	
\begin{figure*}[!t]
		\centering
		\includegraphics[width=\textwidth]{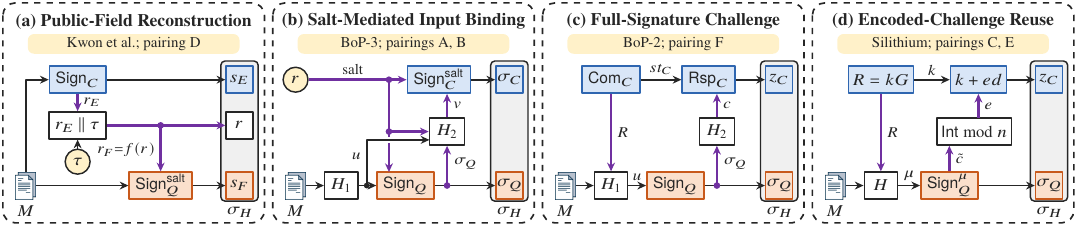}
		\caption{Signing data flow of the tested fusion instances. Blue and
			orange boxes are classical and PQ computations, white boxes are
			public functions, and the right column lists the fields carried in
			$\sigma_H$. In (a), $\tau$ is a fresh 64-bit string and the shared
			field $r$ replaces $r_E$ and $r_F$. In (c), the challenge hashes the
			complete $\sigma_Q$; in (d), it reuses the encoded challenge
			$\widetilde c$ produced inside ML-DSA signing.}
		\label{fig:fusion-mechanisms}
	\end{figure*}

	In Table~\ref{tab:fusion-mechanisms}, $I_C$ and $I_Q$ are the
	component signing inputs. The arrows show data dependencies with
	other inputs omitted. A construction may use several of the
	listed mechanisms. Figure~\ref{fig:fusion-mechanisms} shows the
	signing data flow of the four tested instances and the fields that
	each transmits in $\sigma_H$.
	
	\paragraph{Public-field reconstruction}
	
	In public-field reconstruction, public data produced by one component,
	possibly combined with fresh randomness, determines a randomization field
	used by the other component. The hybrid output carries enough information
	to recover the component fields during verification, allowing recoverable
	fields to be omitted.
	
	Kwon et al.~\cite{kwon2024compact} instantiate this mechanism
	with ECDSA-P-256 and Falcon-512. Write $\sigma_C=(r_E,s_E)$ and
	$\sigma_Q=(r_F,s_F)$, where $r_E$ occupies 256 bits and $r_F$ is the
	320-bit Falcon salt. The remaining Falcon signature data are denoted by
	$s_F$, with fixed format fields understood. Signing proceeds as follows:
	\begin{equation}
		\begin{aligned}
			\sigma_C=(r_E,s_E) &\leftarrow \mathsf{Sign}_C(M),\\
			\tau &\overset{\$}{\leftarrow} \{0,1\}^{64},\\
			r &= r_E\parallel\tau,\\
			r_F &= f(r),\\
			\sigma_Q=(r_F,s_F) &\leftarrow
			\mathsf{Sign}^{\mathrm{salt}}_Q(M;r_F),\\
			\sigma_H &= \mathsf{Pack}(r,s_E,s_F).
		\end{aligned}
		\label{eq:taxonomy-reconstruction}
	\end{equation}
	Here $f$ is the construction's specified public bijection on 320-bit
	strings, and $\mathsf{Sign}^{\mathrm{salt}}_Q$ accepts a caller-selected
	salt. After unpacking $(r,s_E,s_F)$, the verifier reconstructs both
	complete component signatures and checks
	\begin{equation}
		\begin{aligned}
			\widehat\sigma_C &= (\mathsf{Prefix}_{256}(r),s_E),\\
			\widehat\sigma_Q &= (f(r),s_F),\\
			b_C &= \mathsf{Verify}_C(pk_C,M,\widehat\sigma_C),\\
			b_Q &= \mathsf{Verify}_Q(pk_Q,M,\widehat\sigma_Q),\\
			\mathsf{Verify}_H(pk_H,M,\sigma_H) &= b_C\land b_Q.
		\end{aligned}
		\label{eq:taxonomy-reconstruction-verify}
	\end{equation}
	Thus $r$ replaces the separately transmitted fields $(r_E,r_F)$, while
	both signatures remain recoverable. The public ECDSA value $r_E$ is
	distinct from its secret signing nonce.
	
	\paragraph{Salt-mediated input binding}
	
	Salt-mediated input binding uses a salt in two roles: as a randomizing
	input to one component and as authenticated content in the other
	component's signing input. The salt-bearing component also authenticates
	the other component's signature, establishing a dependency through both
	the salt and the signature output.
	
	BoP-3~\cite{janneck2026bird} instantiates this relation using the
	classical component's prescribed salt space $\mathcal{S}_C$:
	\begin{equation}
		\begin{aligned}
			r &\overset{\$}{\leftarrow} \mathcal{S}_C,\\
			u &= H_1(pk_C\parallel pk_Q\parallel M),\\
			\sigma_Q &\leftarrow \mathsf{Sign}_Q(u\parallel r),\\
			v &= H_2(u\parallel\sigma_Q\parallel r),\\
			\sigma_C &\leftarrow \mathsf{Sign}^{\mathrm{salt}}_C(v;r),\\
			\sigma_H &= \mathsf{Pack}(\sigma_C,\sigma_Q).
		\end{aligned}
		\label{eq:taxonomy-bop3}
	\end{equation}
	After unpacking $(\sigma_C,\sigma_Q)$, verification extracts the salt
	using the classical public key and evaluates
	\begin{equation}
		\begin{aligned}
			r' &= \mathsf{ExtSalt}_C(pk_C,\sigma_C),\\
			u' &= H_1(pk_C\parallel pk_Q\parallel M),\\
			v' &= H_2(u'\parallel\sigma_Q\parallel r'),\\
			b_C &= \mathsf{Verify}_C(pk_C,v',\sigma_C),\\
			b_Q &= \mathsf{Verify}_Q(pk_Q,u'\parallel r',\sigma_Q),\\
			\mathsf{Verify}_H(pk_H,M,\sigma_H) &= b_C\land b_Q.
		\end{aligned}
		\label{eq:taxonomy-bop3-verify}
	\end{equation}
	Failure to extract the salt causes rejection. Both complete component signatures are transmitted. The verifier recovers the salt from \(\sigma_C\).
	
	\paragraph{Commitment and challenge coupling}
	
	In commitment and challenge coupling, a classical identification
	commitment enters the PQ signing input, and information produced by the
	PQ signing computation determines the classical challenge. The classical
	response is computed for that challenge using the state associated with
	the commitment. The two refinements below differ in the source of the
	challenge.
	
	\paragraph*{Challenge derived from a complete signature}
	This refinement derives the classical challenge by hashing the complete PQ signature into the challenge space \(\mathcal{C}_C\) of the identification protocol. BoP-2~\cite{janneck2026bird} uses a commitment algorithm \(\mathsf{Com}_C\), a response algorithm \(\mathsf{Rsp}_C\), and a public commitment-recovery algorithm \(\mathsf{ExtCom}_C\). The signing procedure is
	\begin{equation}
		\begin{aligned}
			(R,st_C) &\leftarrow \mathsf{Com}_C(sk_C),\\
			u &= H_1(pk_C\parallel pk_Q\parallel M\parallel R),\\
			\sigma_Q &\leftarrow \mathsf{Sign}_Q(u),\\
			c &= H_2(\sigma_Q)\in\mathcal{C}_C,\\
			z_C &\leftarrow \mathsf{Rsp}_C(sk_C,R,c,st_C),\\
			\sigma_C^{\mathrm{ID}} &:= (c,z_C),\\
			\sigma_H &= \mathsf{Pack}(z_C,\sigma_Q).
		\end{aligned}
		\label{eq:taxonomy-bop2}
	\end{equation}
	The notation $\sigma_C^{\mathrm{ID}}$ identifies the classical
	challenge--response contribution; it is not a standalone signature
	$\sigma_C=\mathsf{Sign}_C(M)$. Its response $z_C$ is explicitly carried
	in $\sigma_H$, whereas its challenge $c$ is recovered from $\sigma_Q$.
	Neither $R$ nor $c$ is transmitted separately. After unpacking
	$(z_C,\sigma_Q)$, verification computes
	\begin{equation}
		\begin{aligned}
			c' &= H_2(\sigma_Q),\\
			R' &= \mathsf{ExtCom}_C(pk_C,c',z_C),\\
			u' &= H_1(pk_C\parallel pk_Q\parallel M\parallel R'),\\
			\mathsf{Verify}_H(pk_H,M,\sigma_H)
			&= \mathsf{Verify}_Q(pk_Q,u',\sigma_Q).
		\end{aligned}
		\label{eq:taxonomy-bop2-verify}
	\end{equation}
	Commitment extractability ensures that the recovered values satisfy
	the identification relation
	$\mathsf{Verify}^{\mathrm{ID}}_C(pk_C,R',c',z_C)=1$ for valid-domain
	inputs~\cite{janneck2026bird}. This relation alone does not
	authenticate $M$; authentication requires consistency with the PQ
	signature on $u'$.
	
	For example, let $pk_C=P=dG$ in a Schnorr identification scheme over a
	subgroup of order $n$. A secret nonce $k$ generates $R=kG$, and the
	response and recovery equations are
	\begin{equation}
		\begin{aligned}
			z_C &= (k+cd)\bmod n,\\
			R' &= z_CG-c'P.
		\end{aligned}
		\label{eq:taxonomy-bop2-schnorr}
	\end{equation}
	A change to $\sigma_Q$ can change the recovered commitment and
	the input to PQ verification. Appendix~\ref{app:security-evidence}
	states the conditions on the identification protocol and PQ
	component for the classical fallback~\cite{janneck2026bird}.
	
	\paragraph*{Reuse of an internal encoded challenge}
	This refinement takes a challenge field already produced by the PQ
	signing computation and converts it to the classical challenge domain
	for use in generating the classical response.
	
	Silithium~\cite{devevey2026compact} instantiates this mechanism using the
	encoded challenge $\widetilde c$ carried by an ML-DSA signature as the
	challenge for a Schnorr response. Let $d$ and $P=dG$ be the classical
	secret and public keys in an elliptic-curve subgroup of order $n$.
	Key generation replaces the ML-DSA secret key's public-key hash with the
	joint hash $tr=H(P\parallel pk_Q)$. With this updated key, signing is
	\begin{equation}
		\begin{aligned}
			k &\overset{\$}{\leftarrow} \{1,\ldots,n-1\},\quad R=kG,\\
			\mu &= H(tr\parallel R\parallel M),\\
			\sigma_Q=(\widetilde c,z_Q,h_Q)
			&\leftarrow \mathsf{Sign}^{\mu}_Q(\mu),\\
			e &= \mathsf{Int}(\widetilde c)\bmod n,\\
			z_C &= (k+ed)\bmod n,\\
			\sigma_C^{\mathrm{ID}} &:= (e,z_C),\\
			\sigma_H &= \mathsf{Pack}(z_C,\sigma_Q).
		\end{aligned}
		\label{eq:taxonomy-silithium}
	\end{equation}
	Superscript \(\mu\) denotes the external-\(\mu\) interface. \(\sigma_C^{\mathrm{ID}}\) denotes classical challenge--response data, not a standalone signature. After unpacking \((z_C,\sigma_Q)\) and decoding \(\widetilde c\) from \(\sigma_Q\), the verifier rejects unless \(0\le z_C<n\). It evaluates
	\begin{equation}
		\begin{aligned}
			e' &= \mathsf{Int}(\widetilde c)\bmod n,\\
			tr' &= H(P\parallel pk_Q),\\
			R' &= z_CG-e'P,\\
			\mu' &= H(tr'\parallel R'\parallel M),\\
			\mathsf{Verify}_H(pk_H,M,\sigma_H)
			&= \mathsf{Verify}^{\mu}_Q(pk_Q,\mu',\sigma_Q).
		\end{aligned}
		\label{eq:taxonomy-silithium-verify}
	\end{equation}
	Both refinements transmit the classical response explicitly and recover
	the challenge from the PQ signature. BoP-2 hashes the complete signature
	through $H_2$, whereas Silithium reuses ML-DSA's internal encoded
	challenge $\widetilde c$.

	\section{Scope and Threat Models}
	\label{sec:scope}
	
	For each application, we identify its security
	requirements and give conditional recommendations for combination modes.
	We benchmark fixed configurations to compare costs within each
	component pairing.
	
	\subsection{Constructions and Experimental Configurations}
	\label{sec:configurations}
	The benchmark comprises six component pairings, A--F, each evaluated
	under concatenation, strong nesting, and fusion. Pairing A is also
	evaluated under weak nesting, giving 19 experimental configurations
	in total. A configuration is identified by its pairing and mode, for
	example, A-concat, A-nest, or A-fuse. Table~\ref{tab:configurations}
	lists the pairings and their fusion instances.
	
	\begin{table*}[t]
		\caption{Component pairings and fusion instances in the 19-configuration benchmark.}
		\label{tab:configurations}
		\centering
		\fontsize{9}{10.5}\selectfont
		\setlength{\tabcolsep}{5pt}
		\renewcommand{\arraystretch}{1.08}
		\begin{tabularx}{0.992\textwidth}{@{}l >{\raggedright\arraybackslash}p{0.16\textwidth} >{\raggedright\arraybackslash}p{0.12\textwidth} Y@{}}
			\toprule
			Pair & Classical component & PQ component & Fusion instance \\
			\midrule
			A & RSA-PSS-3072 & ML-DSA-44 & BoP-3; caller-selected PSS salt. \\
			B & RSA-PSS-3072 & Falcon-512 & BoP-3; Falcon's native salt is sampled independently of the PSS salt. \\
			C & ECDSA-P-256 & ML-DSA-44 & Silithium; the fusion core computes a Schnorr-type response, not an ECDSA signature. \\
			D & ECDSA-P-256 & Falcon-512 & Kwon et al.; a 40-byte shared field permits recovery of Falcon's salt. \\
			E & EC-Schnorr-P-256 & ML-DSA-44 & Silithium; the same fusion core as C, with a different standalone component model. \\
			F & EC-Schnorr-P-256 & Falcon-512 & BoP-2 Figure~6; direct message hash with local P-256 parameters and domain labels. \\
			\bottomrule
		\end{tabularx}
	\end{table*}
	
	All configurations use a common input format $T$, instantiated with
	their suite identifier and public keys. It binds the application
	message, both public keys, application identifier, and application
	context, with fixed domain, version, and full-verification tags.
	The application identifier, context, and encoded hybrid public key are
	length-prefixed. Concatenation signs $T$ independently with both
	components. In both nesting modes, the classical component signs $T$
	first. In strong nesting, the PQ component signs an unambiguous
	encoding of $(T,\sigma_C)$. In A-weak-nest, it signs only $\sigma_C$.
	Verification checks both components on their corresponding inputs.
	These signing dependencies follow the combiners of Bindel et
	al.~\cite{bindel2017transitioning}.
	
	RSA-PSS uses a 3072-bit modulus, SHA-256, MGF1-SHA-256, and a 32-byte
	salt. Standalone ECDSA uses P-256 and SHA-256, with fixed-width
	64-byte IEEE P1363 encoding $r\parallel s$.
	The local standalone EC-Schnorr implementation uses
	P-256 and a 32-byte SHAKE256 challenge, encoding the challenge and
	response in 64 bytes. ML-DSA uses the ML-DSA-44 parameter set.
	Falcon uses the Falcon-512 reference implementation
	Falcon-impl-20211101, dynamic signing, and the padded 666-byte
	signature format. RSA, elliptic-curve operations, and ML-DSA use
	OpenSSL~3.5.4.
	
	Instantiating a fusion construction involves selecting component schemes
	and adapting how their internal values are used and coupled.
	Following the classification of existing constructions in
	Section~\ref{sec:taxonomy-fusion}, we specify the tested fusion
	configurations below. A-fuse and B-fuse follow BoP-3~\cite{janneck2026bird}, using
	separately labelled SHAKE256 hashes with 64-byte outputs and a 32-byte
	PSS salt. The RSA modulus differs from the paper's 2048-bit example.
	C-fuse and E-fuse follow Silithium~\cite{devevey2026compact}, using a
	33-byte compressed P-256 commitment, 64-byte joint-key and message
	hashes, and ML-DSA's external-$\mu$ interface. The 32-byte challenge
	encoded in the ML-DSA signature is used with the EC secret key and nonce
	to compute the 32-byte classical response. Ordinary ML-DSA
	calls instead use its native context interface. D-fuse follows the
	ECDSA--Falcon construction of Kwon et al.~\cite{kwon2024compact}; its
	shared field comprises ECDSA's 32-byte $r$ and eight fresh random bytes,
	mapped to Falcon's 40-byte salt by AES-256-CTR with a fixed public
	all-zero key and IV.
	F-fuse uses a P-256 identification protocol and Falcon-512. After
	generating the classical commitment, it hashes $T$ together with that
	commitment directly, following the dependency in BoP-2 Figure~6~\cite{janneck2026bird}. The
	implementation uses local input encodings and labelled hashes.
	
	The workload covers messages of 64, 1024, 16384, 65536, and
	1048576 bytes. In this benchmark, each complete hybrid signature contains the
	cryptographic payloads and 12 bytes of encoding metadata consisting of a
	4-byte suite identifier and two 4-byte payload-length fields.
	
	\subsection{Security Property and Implications}
	\label{sec:property-conditions}
	
	\paragraph*{Freshness and component failure}
	SUF-CMA implies EUF-CMA for the same keys, adversary, and oracle
	access. The stronger freshness requirement matters when a verifier
	treats a new signature on a signed message as a new authorization.
	Either-component preservation in Eq.~\eqref{eq:formal-preservation}
	specifies which component failures the guarantee must survive.
	
	\paragraph*{Direction of non-separability}
	For a fixed target, recognizer, and oracle access, SNS implies WNS.
	The two SNS directions correspond to separate standalone verifiers.
	A public legacy view that yields a valid pair under the traditional
	component key wins the $\mathrm{SNS}_C$ game for that verification
	rule. An application that authorizes that key solely for hybrid
	use rejects such a standalone signature as a matter of policy.
	
	\paragraph*{Scope of the signing interfaces}
	With only the hybrid signer available, target $H$ gives ordinary
	hybrid EUF-CMA or SUF-CMA. A component target $i$ has an empty
	issuance log in that setting, so validity suffices to win, as in
	$\mathrm{SNS}_i$ with matching key distributions and verification
	interfaces. The full shared-key game adds standalone queries and
	requires evidence for each target of interest~\cite{devevey2026compact}.
	
	\subsection{Application Requirements and Threat Models}
	\label{sec:application-models}
	
\begin{figure*}[!t]
		\centering
		\includegraphics[width=\textwidth]{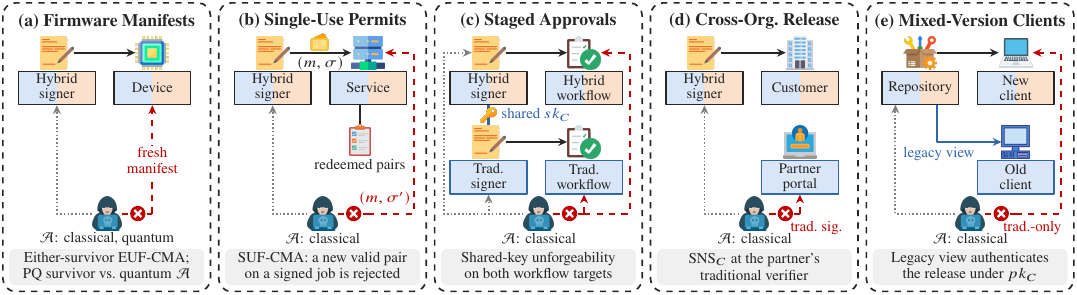}
		\caption{Signing interfaces, verifiers, and forgery targets of the five
			application cases. Solid arrows show issued signatures that the
			verifier accepts. Dotted arrows show the adversary's signing queries,
			and red dashed arrows show forgeries that the verifier must reject.
			The shaded row states the resulting signature requirement.}
		\label{fig:application-models}
	\end{figure*}

	The cases differ in what the verifier authorizes and which signing interfaces share a key. Each verifier obtains the issuer's keys from an authenticated source and checks that they are authorized for the expected use. On the hybrid path, it checks the expected suite and context and verifies the full signature on the prescribed input. The adversary can observe issued signatures, query the signing interfaces specified for the case, and submit objects to verifiers. In all five application cases, signing queries use classical inputs. Where a case considers a quantum attacker, we record its random-oracle access separately. Figure~\ref{fig:application-models} summarizes the signing interfaces, verifiers, and forgery targets of the five cases.
	
	\paragraph*{Firmware manifest authentication}
	A publisher signs a manifest for a device fleet. A device accepts
	firmware only if the full hybrid signature verifies under the
	provisioned update key and the manifest satisfies the payload digest,
	device compatibility, and monotonic sequence checks. The application
	tracks the manifest sequence separately from the firmware version
	to enforce its rollback policy~\cite{rfc9124}. It gives no
	additional authorization to an alternative valid signature on the
	same manifest. The component keys are dedicated to the hybrid suite,
	and devices do not accept a traditional-only update path. The security objective is to reject any fresh,
	unauthorized manifest even if one component fails in the model covered
	by the proof. Against a quantum
	adversary that can break the traditional component, the guarantee must
	hold with the PQ component as the survivor.
	
	\paragraph*{Single-use job permits}
	An issuer signs permits for a service that runs a job once per
	issued permit. The service uses the canonical message-signature
	pair as the permit identifier and rejects an identical pair
	after redemption. The issuer can authorize another execution of
	the same job by issuing a fresh permit. A new accepted pair can
	therefore grant another execution, even when the job details
	have already been signed. We assess a classical adversary with
	hybrid signing access under dedicated, honestly generated keys.
	Both components are assumed secure.
	
	\paragraph*{Staged migration of document approvals}
	An organization upgrades its document approval workflows in stages.
	Upgraded departments issue hybrid approvals. Departments awaiting
	the upgrade still issue standalone traditional approvals. The
	organization retains the same traditional signing key across both
	interfaces until its scheduled key rotation. Each workflow accepts
	only approvals issued for its own use, and the hybrid path verifies
	the full signature. A classical adversary can query both signers.
	We test whether a fresh approval can be accepted on either target
	without issuance on that target~\cite{devevey2026compact}.
	This case assumes the reused component remains secure. Reusing the
	PQ key in another workflow would add signing access and another
	verification target.
	
	\paragraph*{Release approval across organizations}
	A supplier issues hybrid-signed release approvals to upgraded
	customers. An independently operated partner portal still uses the
	supplier's authenticated traditional public key. A valid traditional
	signature on an admissible release statement allows the portal to
	register the release as approved. The supplier intends its hybrid
	approvals for the upgraded customers. It cannot change the partner's
	acceptance rules and needs to keep those approvals from conferring
	authority in the partner's traditional workflow. We assume the
	traditional component remains secure and assess
	a classical adversary with hybrid signing access against the
	partner's traditional verifier~\cite{janneck2026bird}.
	
	\paragraph*{Package distribution to mixed-version clients}
	A package repository publishes one signed release record per version.
	Upgraded clients verify hybrid signatures. Older clients use
	the deployed traditional signature format. Both groups must verify
	the same published record to install the release. The repository
	must provide a public legacy view that authenticates the same
	release and package digest under the traditional key already trusted
	by those clients. Upgraded clients verify the full hybrid signature
	and reject traditional-only credentials on that path. The legacy
	view must satisfy the existing verification rules for the supported
	release records~\cite{rfc9955}.
	
	\subsection{Comparison Types and Limits of Inference}
	\label{sec:comparison-boundaries}
	
	\paragraph*{Within-pair comparisons}
	Section~\ref{sec:methodology} defines the matched comparisons
	against concatenation. Pairing A also permits a comparison of
	weak and strong nesting. The measurements cover complete API
	calls, so a fusion's changes to input hashing, encoding, or
	component interfaces contribute to the measured mode difference.
	
	\paragraph*{Across-pair comparisons}
	Across pairings, changes in algorithms, parameters, and interfaces
	can all affect timings. A shared implementation can also expose
	different interfaces. C-fuse and E-fuse share their Silithium core
	and use different standalone traditional signatures. We draw
	mode comparisons within pairings and evaluate security against
	the application's specific interfaces and acceptance rule.
	
	\section{Evaluation Methodology and Implementation}
	\label{sec:methodology}
	
	\subsection{Benchmark Protocol}
	\label{sec:metrics}
	
	\paragraph*{Comparison Rules and Baselines}
	For each of the 19 configurations, we use the five message lengths in
	Section~\ref{sec:configurations}. At each length, we compare modes within
	the same pairing against concatenation, using the same 100 key sets
	with one classical and one PQ key pair per set. Calls run serially on
	one thread, with concatenation calling the classical component first.
	We obtain the signing and verification times from the uninstrumented
	run. A separate run with the same keys and schedules times the classical,
	PQ, and remaining stages, which sum to its total.
	Table~\ref{tab:environment} lists the measurement environment.
	
	\begin{table}[t]
		\caption{Environment and execution settings for the retained measurements.}
		\label{tab:environment}
		\centering
		\footnotesize
		\begin{tabularx}{\columnwidth}{p{0.11\columnwidth}Y@{}}
			\toprule
			Field & Recorded value \\
			\midrule
			Host & Apple M2, 8 CPU cores (4 performance, 4 efficiency), 8 GiB memory; hardware snapshot recorded for the C rerun. \\
			Platform / build & macOS; Apple Clang 15.0.0. An OS version record common to all batches is unavailable. \\
			Backends & OpenSSL 3.5.4; Falcon reference:Falcon-impl-20211101, dynamic signing, padded signatures. \\
			Scheduling & One sampling process at a time; requested USER\_INITIATED QoS; core affinity and CPU frequency unlocked. \\
			Clock & Thread CPU time, sampled in nanoseconds and reported in $\mu$s. \\
			\bottomrule
		\end{tabularx}
	\end{table}
	
	\paragraph*{Measurement Boundaries}
	The signing and verification timers cover the complete hybrid API
	calls, including input construction, hashing, component computations,
	encoding or parsing, and backend setup. Signing output allocation and
	release are timed. For each key set, mode, length, and operation, the
	first timed batch includes key import and preparation of the working
	state. The last batch includes its release. Both costs are amortized
	over 100 calls using that state. The timer includes runtime cache
	construction, ML-DSA matrix expansion, and Falcon's dynamic FFT, Gram
	matrix, and LDL computations where executed. The code uses its compiled
	constant tables as supplied. Fixture generation, preflight and postflight
	checks, scheduling, and CSV output take place outside the timed batches.
	The timed loop checks return values and signing output lengths.
	
	\paragraph*{CPU Time}
	We use CLOCK\_THREAD\_CPUTIME\_ID and report arithmetic means
	in $\mu$s. For each configuration and message length, we time 100 signing
	and 100 verification calls per key set, giving 10000 calls for each
	operation. The 100 key generations per pairing provide a single mean
	shared across its modes. We define the aggregate CPU cost as
	\begin{equation}
		\bar t_{\mathrm{total}}=\bar t_{\mathrm{KeyGen}}+
		\bar t_{\mathrm{Sign}}+\bar t_{\mathrm{Verify}}.
		\label{eq:lifecycle-mean}
	\end{equation}
	This sum gives the mean CPU cost of one key generation, one signing
	call, and one verification call. Relative to concatenation, the
	percentage change is
	$100(\bar t_{\mathrm{mode}}/\bar t_{\mathrm{concat}}-1)\%$.
	
	\subsection{Implementation Validation}
	\label{sec:validation}
	
	Functional tests cover valid signatures, modified inputs and components,
	and malformed encodings across all 19 configurations. A reference checker
	reconstructs the hybrid inputs and accepts 114 C-generated signatures.
	The C implementation accepts 19 reference signatures. Both use the same
	OpenSSL and Falcon primitives. Component checks pass 180 applicable
	public NIST ACVP/CAVP cases and the upstream Falcon known-answer tests. UndefinedBehaviorSanitizer checks pass on the exercised project and
	vendored C paths. 
	
	\section{Baseline Performance and Cost Decomposition}
	\label{sec:rq1}
	
	\subsection{Encoded Key and Signature Lengths}
	\label{sec:size-memory}
	
\begin{figure}[!t]
		\centering
		\includegraphics[width=\columnwidth]{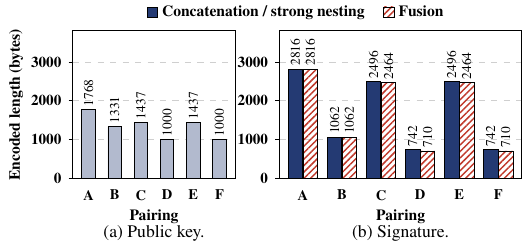}
		\caption{Encoded public-key and signature lengths.}
		\label{fig:encoded-lengths}
	\end{figure}

	Figure~\ref{fig:encoded-lengths} reports encoded lengths in bytes.
	Panel (a) shows public-key lengths by pairing. Panel (b) compares
	fusion signature lengths with those of concatenation and strong nesting.
	Public-key lengths are shared by all modes within each pairing.
	Concatenation and strong nesting have equal signature lengths,
	and A-weak-nest also uses 2816~bytes. Fusion leaves A and B
	unchanged and saves 32~bytes in C through F. The reduction is
	from 2496 to 2464~bytes in C and E and from 742 to 710~bytes
	in D and F. The lengths include the 12-byte envelope and are
	constant across the five message sizes.
	Figure~\ref{fig:encoded-lengths} uses 100 valid verification
	fixtures per configuration and message length, with padded
	Falcon signatures.
	
	\subsection{CPU Time by Operation}
	\label{sec:operation-costs}
	
	We ran the benchmark for all 19 configurations.
	
\begin{figure}[!t]
		\centering
		\includegraphics[width=\columnwidth]{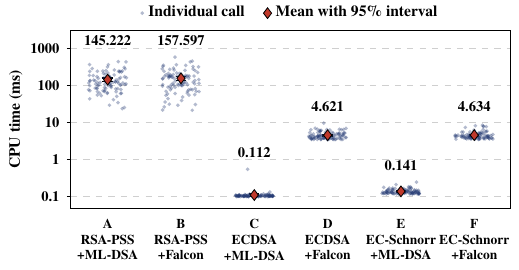}
		\caption{Key-generation CPU time.}
		\label{fig:keygen}
	\end{figure}

	\paragraph*{Key generation}
	In Fig.~\ref{fig:keygen}, dots mark the 100 key-generation calls per
	pairing within one process, diamonds mark their means, and whiskers
	show approximate 95\% intervals. The vertical axis is logarithmic.
	The RSA-PSS pairings A and B have the largest mean generation times,
	145.222 and 157.597~ms, respectively. The EC pairings with Falcon,
	D and F, take about 4.6~ms. C and E, which combine EC keys with ML-DSA,
	take 0.112 and 0.141~ms.
	For signing and verification, the intervals use the 100 key means in
	processing order. For all three operations, we use a $t_{99}$
	approximation and the larger of the ordinary standard error and the
	lag-one HAC standard error.
	
\begin{figure*}[!t]
		\centering
		\includegraphics[width=\textwidth]{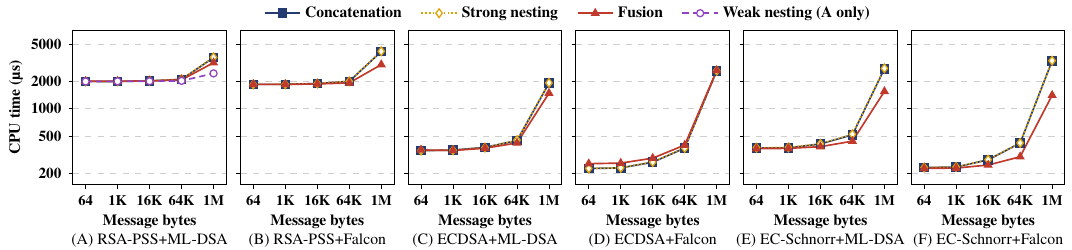}
		\caption{Mean signing CPU time.}
		\label{fig:performance}
	\end{figure*}

\begin{figure*}[!t]
		\centering
		\includegraphics[width=\textwidth]{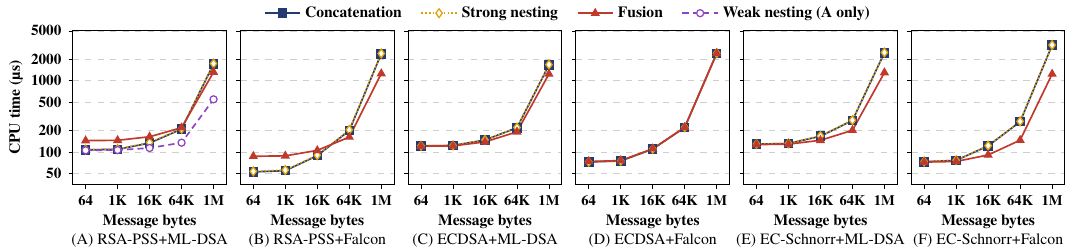}
		\caption{Mean verification CPU time.}
		\label{fig:verify-time}
	\end{figure*}

	\paragraph*{Signing and verification}
	Figures~\ref{fig:performance} and~\ref{fig:verify-time} average the
	per-key signing and verification means over 100 key sets at each
	message length. Each verification batch checks one fixed valid
	signature 100 times per key set. The vertical axis is logarithmic, and
	the five message lengths are placed at equal intervals. Whiskers show
	approximate marginal 95\% intervals, which are within $\pm2\%$ of
	the means and mostly hidden by the markers. On the message-length
	axes, K and M denote KiB and MiB.
	
	Figure~\ref{fig:mode-cpu-change} shows percentage changes in mean CPU
	time relative to concatenation for the same operation, pairing, and
	message length (Sec.~\ref{sec:metrics}). Panels (a) and (b) show
	strong nesting, and panels (c) and (d) show fusion and A-weak-nest
	on a wider scale. Negative values indicate lower CPU time. Whiskers
	show approximate 95\% intervals from the 100 paired key sets. In
	panels (a) and (b), points at the same message length are offset
	horizontally for legibility. Concatenation and strong nesting track each
	other across the five message sizes. Relative to concatenation, the
	strong-nesting signing means change by $-0.53\%$ to $+1.38\%$, and
	verification means by $+0.15\%$ to $+2.05\%$. Of the 30 paired
	intervals per operation, 10 lie above zero and 20 include zero for
	signing, while 27 lie above zero and three include zero for
	verification. Appendix~\ref{app:detailed-measurements} lists the
	means behind these figures.
	
	The fusion means vary with the binding mechanism and message length.
	At 64~B, fusion increases verification CPU time by 34.79\% in A and
	65.57\% in B. At 1~MiB, F's signing mean falls from 3.31 to 1.40~ms
	($-57.68\%$), and its verification mean falls from 3.15 to 1.24~ms
	($-60.49\%$). At the same length, D's fusion changes the signing
	and verification means by $+1.27\%$ and $-0.16\%$, respectively.
	
	\subsection{Interpretation of Mode Differences}
	\label{sec:cost-decomposition}
	
	A-weak-nest gives ML-DSA only the 384-byte RSA signature,
	and RSA still processes $T$. Relative to concatenation, mean
	signing and verification times fall by 0.27\% and 1.39\% at
	64~B and by 32.71\% and 68.10\% at 1~MiB.
	
\begin{figure*}[!t]
		\centering
		\includegraphics[width=\textwidth]{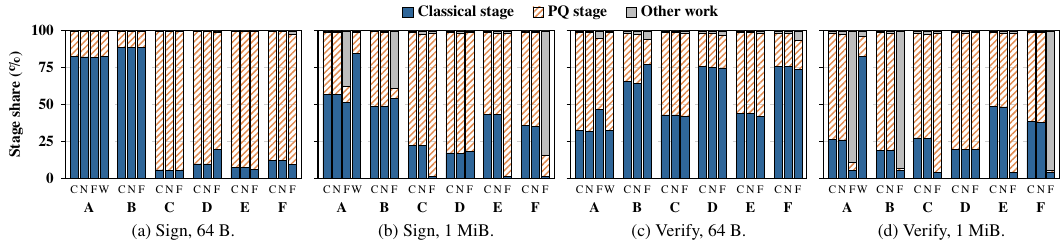}
		\caption{Profiled CPU time shares by stage.}
		\label{fig:stage-shares}
	\end{figure*}

\begin{figure}[!t]
		\centering
		\includegraphics[width=\columnwidth]{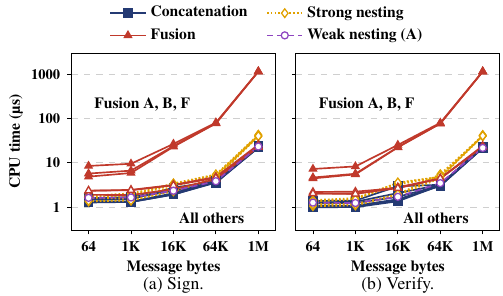}
		\caption{Profiled CPU time outside the component stages.}
		\label{fig:other-cpu}
	\end{figure}

\begin{figure}[!t]
		\centering
		\includegraphics[width=\columnwidth]{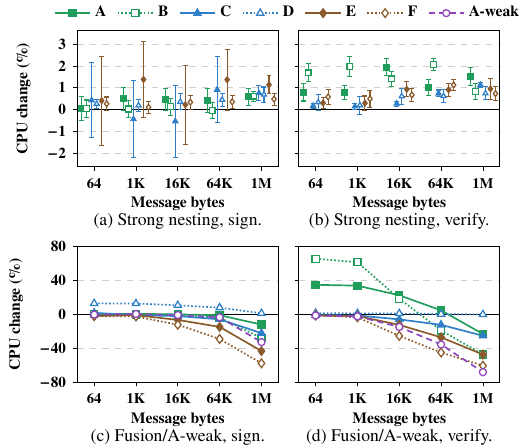}
		\caption{CPU time change relative to concatenation.}
		\label{fig:mode-cpu-change}
	\end{figure}

	Figure~\ref{fig:stage-shares} shows the profiled stage shares at 64~B
	and 1~MiB. Each share divides the stage mean by the sum of the three
	stage means. Figure~\ref{fig:other-cpu} shows, on a logarithmic axis,
	the mean CPU time in $\mu$s outside the two component stages. This time
	includes hashing, binding, and encoding. At 1~MiB, it ranges from 39.6 to
	43.2~$\mu$s with strong nesting and from 21.6 to 24.4~$\mu$s with
	concatenation across the six pairings and both operations. For each pairing, the corresponding differences in the complete signing and verification means, measured without instrumentation, are below 1.6\% (Fig.~\ref{fig:mode-cpu-change}).
	
	F's fusion hashes $T$ with the classical commitment and sends a
	fixed-length digest to Falcon. At 1~MiB, other work takes 1.15~ms
	in both signing and verification, about 84\% and 94\% of the
	respective profiled totals. Its Falcon signing stage takes 2.06~ms
	under concatenation and 0.20~ms under fusion. D's fusion
	reconstructs Falcon's salt from a shared field and passes the full
	$T$ to Falcon. Its Falcon signing stage takes about 2.06~ms in both
	modes.
	
	In Fig.~\ref{fig:stage-shares}, bars are grouped by pairing. The
	letters C, N, F, and W below the bars denote concatenation,
	strong nesting, fusion, and weak nesting, respectively. In
	Fig.~\ref{fig:other-cpu}, each line is one configuration. Filled
	triangles mark the fusion modes of A, B, and F, and open triangles
	those of C, D, and E.
	
	\paragraph*{Results}
	Averaged over the five tested message lengths, strong nesting
	had a higher aggregate CPU cost than concatenation in all six
	pairings (Eq.~\eqref{eq:lifecycle-mean}).
	
	\section{Mapping Security Properties to Application Requirements}
	\label{sec:rq2}
	
	\subsection{Security Requirements by Application}
	\label{sec:case-objectives}
	
	For each acceptance rule and signing access model in
	Section~\ref{sec:application-models}, we identify the required
	security property and the conditions under which a mode supplies it.
	
	\paragraph*{Firmware manifest authentication}
	Firmware authorization attaches to the manifest contents, so
	EUF-CMA suffices under the dedicated hybrid keys. The guarantee
	must survive either component's failure against a classical
	adversary. Against a quantum adversary with classical signing
	queries, it must hold with the PQ component as the survivor in the
	applicable oracle model. The concatenation and strong-nesting
	reductions in Section~\ref{sec:mode-unforgeability} give this
	guarantee under independent key generation, full verification,
	and the required component assumptions~\cite{bindel2017transitioning}.
	
	\paragraph*{Single-use job permits}
	A new valid signature on a signed job description can authorize another execution of the job. With dedicated keys, the service needs SUF-CMA under hybrid signing access and rejects exact replays through its redemption state~\cite{boneh2006strongsigs}. In strong nesting, the outer signer covers the canonical encoding of the job description and the inner signature. A new accepted permit yields a fresh outer input-signature pair, so SUF-CMA of the outer interface supplies the required guarantee~\cite{janneck2026bird}.
	
	\paragraph*{Staged migration of document approvals}
	The two approval workflows share a traditional key, so the ordinary shared-key experiment must protect both targets under access to both signers~\cite{devevey2026compact}. In concatenation, full hybrid verification with a secure, dedicated PQ signer protects the hybrid target. For the standalone target, the two workflows must use disjoint, unambiguously encoded traditional inputs and enforce those domains at signing and verification. Strong nesting can use the same form of domain separation when the dedicated outer PQ signer also binds the approval contents. Domain separation requires a check at the standalone verifier as well as a distinct hybrid input~\cite{rfc9955}.
	
	If the standalone verifier must accept unrestricted inputs, a qualifying fusion proof must protect both the hybrid and standalone targets under the deployed signing oracles and verification rules~\cite{devevey2026compact}.
	
	\paragraph*{Release approval across organizations}
	A hybrid approval must confer no authority at the partner
	portal. This requires $\mathrm{SNS}_C$ under hybrid signing
	access over the portal's admissible input
	domain~\cite{rfc9955}. The proof must cover
	the portal's actual verification rule and existing trusted
	key~\cite{devevey2026compact}. Concatenation
	and nesting with a traditional inner signer expose a complete
	traditional signature. These modes fail the requirement if the
	portal accepts the underlying input under the same key.
	
	\paragraph*{Package distribution to mixed-version clients}
	Legacy clients must accept a public view of the release record
	and package digest under their existing key, signed input, and
	encoding. Upgraded clients require full hybrid
	verification~\cite{rfc9955}. Concatenation can
	supply the legacy view when the traditional component signs the
	input those clients already verify and its signature can be
	encoded in their deployed format.
	
	\subsection{EUF-CMA Reduction}
	\label{sec:mode-unforgeability}
	
	Consider the hybrid EUF-CMA game in Eq.~\eqref{eq:formal-euf} with
	independently generated honest keys and classical signing queries
	to the hybrid interface alone. For fixed suite, public keys,
	application identifier, and context, the input $T=T(M)$ from
	Section~\ref{sec:configurations} is injective in $M$.
	
	\paragraph*{Theorem (Hybrid EUF-CMA)}
	Fix a target component $i$. Suppose an accepting hybrid verification
	allows efficient extraction of a valid target pair $(X_i,\sigma_i)$.
	Suppose also that an efficient simulator embeds the target challenge
	public key, generates the other key locally, and answers hybrid signing
	queries using the prescribed target signing interface. Freshness is
	tested on its message input. In a non-aborting run, each such input
	submitted to the oracle corresponds to a hybrid signing query. For both
	signing and verification, the target input must agree with the result
	of the same fixed sequence of encodings and hashes applied to the
	respective $T$. Each encoding preserves distinctions between
	preceding values even when auxiliary fields differ.
	
	Let \(\epsilon_i\) bound the difference in hybrid winning probability between the honest and simulated games, with an abort counted as failure. Let \(\Delta_i\) bound the collision probability in the hash evaluations that determine target inputs for simulated signing and final verification. For any hybrid adversary \(\mathcal A\), there is a target EUF-CMA adversary \(\mathcal B_i\) such that
	\begin{equation}
		\operatorname{Adv}^{\rm EUF}_{H}(\mathcal A)
		\leq \operatorname{Adv}^{\rm EUF}_{i}(\mathcal B_i)
		+\epsilon_i+\Delta_i .
		\label{eq:mode-euf-generic}
	\end{equation}
	
	\paragraph*{Proof}
	The reduction simulates the game and records every input it submits
	to the target signing oracle. From an accepting forgery on a fresh
	message $M^*$, it extracts $(X_i^*,\sigma_i^*)$. If $X_i^*$ equals
	a recorded input, the two computations start from different values
	of $T$, by injectivity, and end at the same value. At the first
	operation where the values coincide, the preceding values are
	distinct. Encoding preserves that distinction, so the operation
	must be a hash evaluated on two distinct inputs with equal outputs.
	Outside this collision event, $X_i^*$ is fresh for the target signer
	and the extracted pair wins its EUF-CMA game. Accounting for the
	collision probability and the simulation error gives
	Eq.~\eqref{eq:mode-euf-generic}.
	
	\paragraph*{Reduction for concatenation and strong nesting}
	Fix the target $i$ and generate the other key locally. For each
	concatenation signing query on $M$, ask the target oracle to sign
	$T$ and sign $T$ locally with the other key. In strong nesting,
	a reduction to the classical signer first queries its oracle on
	$T$, then signs $\mathsf{Enc}(T,\sigma_C)$ locally with the
	post-quantum key. A reduction to the post-quantum signer first
	produces $\sigma_C$ locally, then sends
	$\mathsf{Enc}(T,\sigma_C)$ to its oracle. Each simulation uses
	one target signing query per hybrid signing query and reproduces
	the corresponding signer exactly.
	
	Full verification of an accepting forgery on \(M^*\) supplies two valid component signatures. The reduction outputs the target signature on \(T^*\) for concatenation or the inner target of nesting, and on \(\mathsf{Enc}(T^*,\sigma_C^*)\) for the outer target. Since \(M^*\) is fresh, so is \(T^*\). The outer encoding retains \(T^*\), so the outer input is fresh. Thus \(\epsilon_i=\Delta_i=0\) for both choices of target in either mode. Let \(P=\mathrm{EUF\text{-}CMA}\). Eq.~\eqref{eq:mode-euf-generic} gives
	\begin{equation}
		\bigl(G_C(P)\lor G_Q(P)\bigr)\Longrightarrow G_H(P)
		\label{eq:euf-concat-nest-conclusion}
	\end{equation}
	in the game specified above. In particular, if both component
	signers satisfy EUF-CMA, their concatenation and strong nesting
	do as well~\cite{bindel2017transitioning}.
	
	\paragraph*{Reduction for fusion}
	Fix a target $i$ and write $\bar i$ for the other component.
	A direct reduction is available when fusion signing admits the
	following execution with the prescribed target oracle $\mathcal O_i$:
	\begin{equation}
		\begin{aligned}
			(X_i,a_i,s_i)&\gets\mathsf{Prepare}_i(T,pk_H,sk_{\bar i}),\\
			\sigma_i&\gets\mathcal O_i(X_i;a_i),\\
			\sigma_H&\gets\mathsf{Complete}_i(s_i,\sigma_i,sk_{\bar i}).
		\end{aligned}
		\label{eq:fusion-oracle-execution}
	\end{equation}
	The preparation step generates the signing input, any parameter
	$a_i$ permitted by the target interface, and state $s_i$. The
	completion step uses that state and the returned signature to
	finish the coupled computations. Both local steps draw their
	randomness as specified by the fusion signer.
	
	The reduction embeds the target challenge public key and generates
	$sk_{\bar i}$ locally. It answers each adaptive hybrid signing
	query by running Eq.~\eqref{eq:fusion-oracle-execution}. If this
	execution reproduces the honest signing view under the same key
	distribution and public oracle model, it gives $\epsilon_i=0$.
	For a different signing schedule that requires programming a
	public oracle, the reduction must establish the simulation in a
	model permitting that programming and account for its loss in
	$\epsilon_i$.
	
	On an accepting hybrid forgery on $M^*$, the reduction recovers
	$(X_i^*,\sigma_i^*)$ from the hybrid verification computation and
	submits it to the target challenger. The recovered signature must
	pass the target verifier on the recovered input. If $X_i^*$ was
	queried before, the distinct values $T(M^*)$ and $T(M)$ for the
	corresponding query must yield the same input. The encoding
	and hash conditions of the theorem bound the probability of this
	event by $\Delta_i$. Thus Eq.~\eqref{eq:mode-euf-generic} establishes
	$G_i(P)\Rightarrow G_H(P)$ whenever these simulation and
	extraction conditions hold with negligible losses.
	
	If at least one direction admits the reduction, EUF-CMA of both
	component interfaces suffices for the resulting fusion construction.
	If both directions admit it in the same game,
	Eq.~\eqref{eq:euf-concat-nest-conclusion} holds for fusion as well.
	Appendix~\ref{app:proof-instantiations} checks the directions and
	the target interfaces for the tested configurations.
	
	\subsection{Security Eligibility by Application}
	\label{sec:eligible-candidates}
	
	Table~\ref{tab:application-security} gives the conditions under
	which each recommended mode is eligible. To assess a configuration, we
	identify which verifier must reject a forgery and which signing
	interfaces the adversary can query. Section~\ref{sec:mode-unforgeability}
	supplies the hybrid-only EUF-CMA argument. For a shared-key deployment, the proof must cover both the hybrid and standalone forgery targets when the adversary has access to both deployed signing interfaces.
	
	For mixed-version distribution, a public traditional view can make
	a hybrid construction eligible by enabling legacy verification.
	A view that the partner portal accepts as a standalone approval
	violates the required non-separability in the cross-organization
	case. The acceptance rule determines which configurations enter
	the cost comparison in Section~\ref{sec:rq3}.
	
	\begin{table*}[!t]
		\caption{Signature requirements and mode recommendations for the five applications.
			Each case assumes authenticated verification keys.}
		\label{tab:application-security}
		\centering
		\footnotesize
		\setlength{\tabcolsep}{5pt}
		\renewcommand{\arraystretch}{1.08}
		\begin{tabularx}{\textwidth}{@{}>{\raggedright\arraybackslash}p{0.15\textwidth} >{\raggedright\arraybackslash}p{0.21\textwidth} Y Y@{}}
			\toprule
			Application & Signature requirement & Recommended mode & Conditions \\
			\midrule
			Firmware manifest &
			Either-survivor EUF-CMA against a classical adversary and
			PQ-survivor EUF-CMA against a quantum adversary. &
			Concatenation for a verify-many workload. &
			Independent keys dedicated to hybrid use, full verification,
			and an encoding that fits. The survivor proof must cover the
			adversary and oracle model~\cite{bindel2017transitioning}. \\
			Single-use job permits &
			Ordinary SUF-CMA with dedicated keys and classical hybrid signing
			queries. &
			Nesting with a SUF-CMA outer signer. &
			The outer signer covers a canonical encoding of the job description
			and inner signature. The service tracks redeemed permits. \\
			Staged migration of document approvals &
			Ordinary shared-key unforgeability for both workflow targets under
			access to both signers. &
			Concatenation with enforced input separation. Fusion with a proof
			for both targets if the standalone verifier keeps its unrestricted
			domain. &
			Both paths must enforce separation for concatenation. For fusion,
			check the deployed oracles and verification rules against the proof. \\
			Release approval across organizations &
			$\mathrm{SNS}_C$ at the partner's verifier under hybrid signing access. &
			Fusion with a traditional-target $\mathrm{SNS}_C$ proof. &
			The traditional response is bound to the hybrid context. The proof
			covers the portal's actual inputs and existing key. \\
			Package distribution to mixed-version clients &
			A public view that authenticates the release and digest at the
			traditional receiver. &
			Concatenation with a traditional signature on the legacy input. &
			Test the view against the old client's key, input, and format.
			Upgraded clients verify both components. \\
			\bottomrule
		\end{tabularx}
	\end{table*}
	
	\section{Selection Boundaries under Deployment Constraints}
	\label{sec:rq3}
	
	\subsection{Selection Criteria}
	\label{sec:selection-objectives}
	
	The application requirements in Table~\ref{tab:application-security}
	determine which modes can enter the cost comparison. The encoded
	signature must then fit the space reserved for it. The sizes in
	Fig.~\ref{fig:encoded-lengths} include the signature envelope. A budget
	for the complete transmitted object must also account for its other
	fields.
	
	\label{sec:workload-variation}
	For mode $x$ and message length $m$, let $s_x(m)$ and $v_x(m)$
	be the mean signing and verification CPU times within a pairing.
	For $r$ verifications per signing call, the combined CPU cost
	per signature on the benchmark host, excluding key generation,
	is
	\begin{equation}
		C_x(m,r)=s_x(m)+r\,v_x(m).
		\label{eq:rq3-mode-cpu}
	\end{equation}
	A shared key-generation schedule adds the same term to every mode
	within the pairing.
	
	At $r\geq9$, concatenation had a lower modeled mean CPU cost than
	strong nesting at all 30 tested pairing and message-length combinations.
	The strong-nesting verification mean was higher at each combination,
	so the mean gap increases with $r$ in this model. At $r=9$, we formed
	the combined CPU difference for each of the 100 shared key sets.
	Using the interval calculation in Section~\ref{sec:rq1}, 24 pointwise
	approximate 95\% intervals favored concatenation and six included zero.
	
	\subsection{Signature Budgets and Workload Trade-offs}
	\label{sec:selection-boundaries}
	
	The signature budget can decide among modes before CPU time is
	considered. For pairings D and F, the fusion signatures are
	710~bytes, while concatenation and strong nesting each need
	742~bytes (Fig.~\ref{fig:encoded-lengths}). A budget of 710--741~bytes
	therefore leaves fusion as the only tested mode that fits for
	either pairing. It remains a candidate only if it meets the
	application's security requirements in Table~\ref{tab:application-security}.
	
	For each mode that meets the security and signature size constraints, check any separate CPU limits for signing and verification before comparing aggregate costs. The
	signer-side budget covers the full signing call, including both
	sequential component calls in strong nesting. At a fixed pairing
	and message length, let $s_x$ and $v_x$ denote the corresponding
	means in Eq.~\eqref{eq:rq3-mode-cpu}. If mode $x$ takes more signing time
	than mode $y$ and less verification time, its modeled cost is lower
	when $r(v_y-v_x)>s_x-s_y$.
	
\begin{figure*}[!t]
		\centering
		\includegraphics[width=\textwidth]{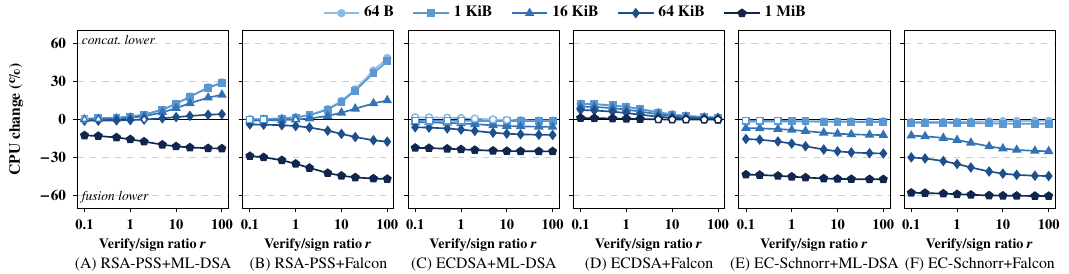}
		\caption{Change in modeled CPU cost $C_x(m,r)$ of fusion relative to
			concatenation. Open markers: the 95\% interval of the paired
			difference includes zero.}
		\label{fig:selection-boundary}
	\end{figure*}

	Figure~\ref{fig:selection-boundary} applies Eq.~\eqref{eq:rq3-mode-cpu}
	to fusion and concatenation, plotting
	$100(C_{\mathrm{fuse}}/C_{\mathrm{concat}}-1)\%$ against $r$.
	Open markers denote settings where the pointwise approximate 95\%
	interval of the paired cost difference includes zero. We evaluated
	these intervals for $0\leq r\leq100$.
	In E and F, fusion has the lower mean cost at every message length
	and ratio. The same holds in C from 1~KiB upward. At 64~B, C's
	interval includes zero up to $r\approx11.6$ and favors fusion beyond
	that ratio. In D, concatenation has the lower cost from 64~B to
	64~KiB. At 1~MiB, D's interval favors concatenation at small $r$ and
	includes zero from $r\approx2.9$.
	
	For the RSA pairings, the preferred mode depends on message length
	and workload. Fusion costs less at 1~MiB in A and from 64~KiB upward
	in B. For A at 64~KiB, the mean costs cross at $r\approx2.1$, with
	fusion lower below this ratio and concatenation lower above it. The
	interval includes zero for $r$ between about 1.1 and 3.2. For B at
	16~KiB, the crossing is at $r\approx1.1$, and the interval includes
	zero between about 0.6 and 1.5. At the shorter lengths of both pairings, the
	intervals favor concatenation once $r$ exceeds about 0.4. These
	boundaries rank CPU cost only. Fusion is a candidate only where it
	meets the requirements in Table~\ref{tab:application-security}.
	
	\section{Discussion and Conclusion}
	\label{sec:discussion}
	
	The CPU differences describe the measured configurations and
	backends. A fusion can change which input a component processes
	and which signing interface it uses. The workload model uses
	fixed per-call CPU costs. Device latency, parallel throughput,
	and peak memory require measurements on the target deployment.
	
	Security conclusions depend on the acceptance rules and signing
	access in Section~\ref{sec:application-models}. A deployment that
	adds a standalone signer, reuses a key, or changes its acceptance
	rule needs a proof for those interfaces. For shared-key migration,
	the local encodings and interfaces must match a proof that covers
	both targets.
	
	Across these configurations, the signature budget and the
	number of verifications per signing call can favor different
	modes. We use the security requirements to determine which
	configurations are eligible, then apply the measured lengths
	and CPU costs to that candidate set.
	
	
	\appendices
	\section{Security Evidence for the Experimental Configurations}
	\label{app:security-evidence}
	
	Appendix~\ref{app:security-assumptions} defines the proof assumptions
	used in this section.
	
	\paragraph*{Application of the unified theorem to the tested interfaces}
	\label{app:proof-instantiations}
	Section~\ref{sec:mode-unforgeability} gives the concatenation
	and strong-nesting reductions.
	In A-weak-nest the inner RSA-PSS signer also signs $T$. The simulator
	uses that signature as the message for the locally keyed outer signer.
	The encoding argument establishes the inner-target result for this
	configuration~\cite{bindel2017transitioning}.
	
	\emph{A/B-fuse.} Write $u=H_1(T)$ and let $r$ be the 256-bit
	PSS salt. The post-quantum branch uses $u\parallel r$ and a
	native ML-DSA-44 or Falcon-512 oracle. With the RSA key generated
	locally, the reduction samples $r$ before querying this oracle
	and completes PSS with the same salt. The signing simulation is
	exact. On acceptance the verifier recovers the salt from the PSS
	signature and checks the post-quantum signature on the recovered
	input. A forgery on fresh $T^*$ with a repeated oracle input
	implies $H_1(T^*)=H_1(T_j)$ for some earlier $T_j$. Thus the
	binding loss is bounded by the collision probability of
	$H_1$~\cite{janneck2026bird}.
	
	The RSA-PSS branch uses \(H_2(u\parallel\sigma_Q\parallel r)\) as its target input. In the classical programmable ROM, the reduction requests a native PSS signature on an independent uniform \(v\in\{0,1\}^{512}\), extracts its salt \(r\), and signs \(u\parallel r\) with the local post-quantum key. It sets \(H_2(u\parallel\sigma_Q\parallel r)=v\) at a fresh oracle input and aborts if the input was already assigned~\cite{janneck2026bird}. This uses independent labelled hash domains, independent component-internal hashes, and equality in distribution between native PSS and PSS with a uniformly sampled supplied salt. Since the uniform salt is independent of prior history, each assigned input forbids at most its 256-bit suffix. For \(q_S\) hybrid signing queries and at most \(q_2\) distinct inputs to \(H_2\), \(\epsilon_C\leq q_S q_2 2^{-256}\). The binding loss is bounded by the sum of the \(H_1\) and \(H_2\) collision probabilities. In this ROM, each term for \(H_j\) is at most \(\binom{q_j}{2}2^{-512}\) for at most \(q_j\) distinct inputs, including the signing and final verification evaluations.
	
	\emph{C/E-fuse and F-fuse.} Both use the post-quantum target
	and can simulate signing by generating the EC key, nonce, and
	commitment $R$ locally before querying the target oracle, then
	computing the response using its output. Verification recovers
	$R$ from the signature. The C/E authenticated input is
	$\mu=H(tr\parallel R\parallel T)$ with fixed-length $tr$ and
	$R$, and the target is the ML-DSA-44 external-$\mu$ interface
	\cite{devevey2026compact}. The F input
	is $H_F(T\parallel R)$ with a fixed-length compressed P-256
	commitment, where $H_F$ denotes the labelled BoP-2 message hash.
	F uses the native Falcon-512 interface
	\cite{janneck2026bird}.
	Each branch has an exact simulation in its specified interface
	game, and its binding loss is bounded by the collision
	probability of its message hash in that model.
	
	\emph{D-fuse.} Both verification inputs are $T$ and hence
	have zero binding loss. In the ECDSA branch, the oracle must
	match the local randomized P-256/SHA-256 signature distribution.
	The reduction uses the returned ECDSA field to derive the salt
	and completes Falcon locally. In the Falcon branch it generates
	the ECDSA signature locally, derives the salt, and queries a
	caller-selected-salt Falcon oracle with freshness measured on
	$T$. These simulations use the verification reconstruction in
	Kwon et al.~\cite{kwon2024compact}.
	
	\emph{EUF-CMA consequences.} For the tested fusion instances, a
	sufficient target is native ML-DSA-44 for A, native Falcon-512
	for B and F, external-$\mu$ ML-DSA-44 for C and E, and
	the matching randomized P-256/SHA-256 ECDSA interface for D.
	EUF-CMA of these targets and collision resistance of their
	respective message hashes give EUF-CMA for all six fusion
	instances in the hybrid-only game.
	
	BoP-3, the basis of A-fuse and B-fuse, gives SUF-CMA in the ROM if
	at least one component meets SUF-CMA and the traditional component
	has a salt-unique signing interface. The salt must be uniform over
	the prescribed space. The proof requires caller-selected salts and
	public salt extraction, which the PSS implementation provides.
	The concrete bound depends on the local modulus and hash choices
	and on the PQ signature spreadness~\cite{janneck2026bird}.
	
	The BoP-2 result gives SUF-CMA in the ROM with a commitment-extractable identification scheme with unique responses. It uses either PQ SUF-CMA or the identification scheme's PIMP-PA security together with PQ message-bound security (MBS) and random-message validity (RMV). The challenge-space and spreadness terms in the bound must be negligible. Applying the theorem to F-fuse requires checking these hypotheses for its P-256 parameters, encodings, and hash domains~\cite{janneck2026bird}.
	
	D-fuse follows the shared-field design of Kwon et al. Their EUF-CMA
	result assumes a secure surviving component and the prescribed
	complete-forger interface for the failed component. The local salt
	distribution and public mapping must satisfy the reduction~\cite{kwon2024compact}. Local validation rules
	out SUF-CMA for D-fuse, C-concat, and D-concat under the exact-object
	acceptance rule.
	
	For Silithium, ML-DSA EUF-CMA and SUF-CMA give ordinary and strong
	hybrid-target unforgeability in the QROM, respectively. In the ROM,
	the hybrid-target assumptions depend on the component model. The
	source gives routes based on discrete-log hardness for BUFF-Schnorr,
	ECDSA key-recovery hardness for the ECDSA coexistence model, or the
	specified module-LWE and module-SIS assumptions. Strong hybrid
	unforgeability on these ROM routes also requires the source's
	additional module-SIS assumption. Component targets have separate
	assumptions~\cite{devevey2026compact}.
	
	The shared-key game in Eq.~\eqref{eq:formal-heu} follows Silithium's
	Hybrid Unforgeability definition~\cite{devevey2026compact}.
	C-fuse uses
	the ECDSA coexistence model. E-fuse uses the same fusion core,
	and its standalone EC-Schnorr interface differs from the
	BUFF-transformed interface in the source. Using the component-target guarantees requires matching the local signing and verification interfaces, the encodings, and the hash lengths to the respective models.
	
	For strong nesting, the source proves recognizer-based non-separability
	for the outer component with classical signing queries; the inner
	signature remains separable~\cite{bindel2017transitioning}.
	BoP's black-box PQ signatures remain separable, and BoP-3 does not give
	strong non-separability for its classical component
	either~\cite{janneck2026bird}. Silithium's component-target
	games cover separation as a restricted attack, subject to the specified
	component algorithms and assumptions.
	
	\section{Definitions of Assumptions Used by the Proofs}
	\label{app:security-assumptions}
	
	\paragraph{Identification schemes}
	Let $V_{\rm ID}(pk,R,c,z)$ verify a commitment $R$, challenge $c$,
	and response $z$. A passive transcript oracle returns an honest
	$(R,c,z)$ generated with a uniform challenge. In the parallel
	impersonation under passive attack (PIMP-PA) game, an adversary receives
	the honest $pk$, this transcript oracle, and a challenge oracle.
	Each challenge query supplies $R$ and receives a uniform $c$ from
	the challenge space. The oracle records $(R,c)$, and the adversary
	wins if it outputs a verifying transcript $(R^*,c^*,z^*)$ with
	$(R^*,c^*)$ in the record. The proof specifies the challenge-query
	bound. In the computational unique responses (UR) game, an adversary
	with the honest $pk$ and passive transcript oracle wins if
	\[
	z\ne z'\ \land\
	V_{\rm ID}(pk,R,c,z)=V_{\rm ID}(pk,R,c,z')=1 .
	\]
	Commitment extractability means that
	$\mathsf{ExtCom}(pk,c,z)$ efficiently recovers an accepting commitment
	from $pk,c,z$ for the prescribed keys and inputs. For these inputs,
	$V_{\rm ID}(pk,\mathsf{ExtCom}(pk,c,z),c,z)=1$.
	The BoP experiments also give the adversary access to the random
	oracles used by the identification scheme~\cite{janneck2026bird}.
	
	\paragraph{Message-bound signatures and random-message validity}
	In the message-bound signatures (MBS) game the adversary chooses
	$(pk,m_1,m_2,\sigma)$ and wins when
	\begin{equation}
		m_1\ne m_2,\qquad V(pk,m_1,\sigma)=V(pk,m_2,\sigma)=1 .
		\label{eq:formal-mbs}
	\end{equation}
	This is the MBS experiment of
	Brendel et al.~\cite{brendel2021ed25519}
	and Cremers et al.~\cite{cremers2021buff}.
	For random-message validity (RMV), an adversary with random-oracle
	access first fixes $(pk,\sigma,x)$. The challenger independently
	samples $m$ uniformly from a specified set $\mathcal M$. The adversary
	wins if $V(pk,m\Vert x,\sigma)=1$. The suffix $x$ may be empty.
	The bound depends on $|\mathcal M|$~\cite{janneck2026bird}.
	
	Janneck's reduction bounds the RMV advantage by the sum of
	$\sqrt{\operatorname{Adv}_{\rm MBS}}$ and $1/|\mathcal M|$. When
	$1/|\mathcal M|$ is negligible, MBS implies RMV. The reverse implication
	fails~\cite{janneck2026bird}.
	
	\paragraph{Signature spreadness and salt uniqueness}
	Signature spreadness is quantified by
	\[
	\gamma_\Sigma =
	\max_{m,\sigma}\Pr[\mathsf{Sign}(sk,m)=\sigma],
	\]
	where the probability includes the oracle choice, key generation,
	and signing randomness. The min-entropy bound is
	$-\log_2\gamma_\Sigma$~\cite{janneck2026bird}.
	In the salt-based interface, $\mathsf{SignSalt}(sk,m,r)$ uses a
	prescribed salt $r$, and the public extractor
	$\mathsf{Ext}(pk,\sigma)$ recovers it. Sampling $r$ uniformly and
	calling $\mathsf{SignSalt}$ has the same signature distribution as
	ordinary signing. Salt uniqueness means that for a fixed admissible
	$pk,m,r$,
	\[
	\bigl|\{\sigma: V(pk,m,\sigma)=1
	\ \land\ \mathsf{Ext}(pk,\sigma)=r\}\bigr|=1.
	\]
	BoP-3 uses this fixed-salt condition in its
	proof~\cite{janneck2026bird}.
	
	\paragraph{Complete forger}
	For a component with a signature represented as $(r,s)$,
	a polynomial-time complete forger $F^c$ in the model of Kwon et al.
	satisfies
	\[
	\Pr[V(pk,m,(r,F^c(pk,m,r)))=1]=1
	\]
	for the specified keys, messages, and admissible prescribed field $r$.
	The algorithm makes no signing-oracle queries. This is the capability
	used to model a failed component in that reduction~\cite{kwon2024compact}.
	
	\paragraph{Computational problems}
	The collision game asks for distinct \(x,x'\) such that \(h(x)=h(x')\). The discrete logarithm game in a prime-order group with generator \(g\) asks for \(k\) given \(g^k\) for a uniform exponent \(k\). For ECDSA key recovery in the coexistence proof, the challenger generates an ECDSA key pair with private scalar \(d\). An adversary with the public key and the specified ECDSA signing access wins by outputting \(d^*=d\)~\cite{devevey2026compact}. For Module-SIS, given a uniformly sampled matrix \(B\) over \(R_q\), the adversary must find a nonzero vector \(z\) satisfying \(Bz=0\bmod q\) and the specified norm bound. For Module-LWE, the adversary distinguishes \((B,Bs+e)\) from \((B,u)\), where \(u\) is uniform and \(s,e\) are sampled from the short-secret and error distributions specified by the instantiation. The advantage is the absolute difference between the two acceptance probabilities~\cite{devevey2026compact}.
	
	\section{Detailed CPU Measurements}
	\label{app:detailed-measurements}
	
	Table~\ref{tab:cpu-means} gives the signing and verification means
	plotted in Figs.~\ref{fig:performance} and~\ref{fig:verify-time}, with
	the half-widths of their approximate 95\% intervals. These marginal
	intervals do not replace the paired comparison in
	Fig.~\ref{fig:mode-cpu-change}, which uses the differences within each
	key set. Table~\ref{tab:other-cpu} gives the profiled CPU time outside
	the component stages from Fig.~\ref{fig:other-cpu}. It comes from the
	separate instrumented run and should not be subtracted from the means
	in Table~\ref{tab:cpu-means}.
	
	The accompanying reproducibility package provides the
	per-key signing and verification means in processing order.
	The analysis script reproduces the paired comparisons behind
	Figs.~\ref{fig:mode-cpu-change} and~\ref{fig:selection-boundary}
	and the interval counts at $r=9$ in
	Section~\ref{sec:selection-objectives}.
	
	\begin{table*}[!t]
		\caption{Mean signing and verification CPU time in $\mu$s, with approximate 95\% interval half-widths.}
		\label{tab:cpu-means}
		\centering
		\fontsize{7}{8.6}\selectfont
		\setlength{\tabcolsep}{3.2pt}
\begin{tabular}{@{}l*{10}{r}@{}}
\toprule
& \multicolumn{5}{c}{Sign} & \multicolumn{5}{c}{Verify} \\
\cmidrule(lr){2-6}\cmidrule(l){7-11}
Configuration & 64~B & 1~KiB & 16~KiB & 64~KiB & 1~MiB & 64~B & 1~KiB & 16~KiB & 64~KiB & 1~MiB \\
\midrule
A-concat & $1980.2{\pm}24.9$ & $1975.7{\pm}22.8$ & $2004.7{\pm}24.5$ & $2078.5{\pm}24.6$ & $3594.4{\pm}42.8$ & $107.1{\pm}1.2$ & $109.0{\pm}1.5$ & $133.6{\pm}1.7$ & $209.7{\pm}2.7$ & $1719.2{\pm}19.9$ \\
A-nest & $1981.3{\pm}22.7$ & $1985.4{\pm}24.6$ & $2014.2{\pm}25.3$ & $2087.2{\pm}25.8$ & $3615.8{\pm}46.0$ & $108.0{\pm}1.3$ & $109.9{\pm}1.6$ & $136.2{\pm}1.8$ & $211.8{\pm}2.5$ & $1745.0{\pm}23.0$ \\
A-fuse & $1985.4{\pm}23.2$ & $1987.9{\pm}24.2$ & $2003.3{\pm}22.1$ & $2057.3{\pm}24.9$ & $3160.3{\pm}37.4$ & $144.4{\pm}1.8$ & $145.9{\pm}2.0$ & $163.6{\pm}2.1$ & $219.5{\pm}2.7$ & $1320.7{\pm}16.3$ \\
A-weak-nest & $1974.9{\pm}22.8$ & $1983.5{\pm}24.5$ & $1988.1{\pm}25.6$ & $2006.5{\pm}24.8$ & $2418.5{\pm}30.9$ & $105.6{\pm}1.2$ & $106.4{\pm}1.4$ & $113.7{\pm}1.5$ & $135.2{\pm}1.7$ & $548.4{\pm}6.6$ \\
\addlinespace[2pt]
B-concat & $1836.9{\pm}22.0$ & $1839.4{\pm}21.7$ & $1873.3{\pm}22.5$ & $1983.4{\pm}23.7$ & $4176.9{\pm}47.0$ & $52.6{\pm}0.7$ & $54.7{\pm}0.8$ & $88.9{\pm}1.2$ & $199.9{\pm}2.2$ & $2393.1{\pm}26.5$ \\
B-nest & $1837.9{\pm}22.0$ & $1840.0{\pm}21.8$ & $1876.0{\pm}22.9$ & $1982.8{\pm}23.2$ & $4203.0{\pm}49.5$ & $53.5{\pm}0.7$ & $55.8{\pm}0.8$ & $90.2{\pm}1.2$ & $204.0{\pm}2.5$ & $2413.2{\pm}26.5$ \\
B-fuse & $1838.5{\pm}21.3$ & $1835.8{\pm}20.6$ & $1856.0{\pm}21.5$ & $1908.1{\pm}21.3$ & $3012.5{\pm}35.6$ & $87.0{\pm}1.2$ & $88.3{\pm}1.4$ & $105.3{\pm}1.5$ & $162.1{\pm}2.2$ & $1260.0{\pm}15.1$ \\
\addlinespace[2pt]
C-concat & $349.7{\pm}4.5$ & $354.8{\pm}4.6$ & $379.6{\pm}4.7$ & $450.0{\pm}5.2$ & $1893.0{\pm}4.7$ & $121.9{\pm}0.2$ & $123.3{\pm}0.3$ & $147.3{\pm}0.2$ & $219.0{\pm}0.5$ & $1664.2{\pm}2.3$ \\
C-nest & $351.3{\pm}4.9$ & $353.3{\pm}5.0$ & $377.6{\pm}4.5$ & $454.1{\pm}5.5$ & $1907.4{\pm}5.1$ & $122.1{\pm}0.3$ & $123.5{\pm}0.2$ & $147.7{\pm}0.2$ & $220.6{\pm}0.4$ & $1682.9{\pm}2.9$ \\
C-fuse & $356.0{\pm}5.0$ & $351.2{\pm}4.8$ & $371.8{\pm}4.8$ & $423.7{\pm}4.7$ & $1473.5{\pm}5.0$ & $120.8{\pm}0.3$ & $121.7{\pm}0.3$ & $138.6{\pm}0.2$ & $191.9{\pm}0.3$ & $1243.9{\pm}1.6$ \\
\addlinespace[2pt]
D-concat & $223.6{\pm}2.6$ & $227.1{\pm}2.8$ & $261.8{\pm}3.2$ & $372.9{\pm}4.3$ & $2570.1{\pm}28.4$ & $72.5{\pm}0.9$ & $74.8{\pm}1.0$ & $109.9{\pm}1.4$ & $221.1{\pm}2.6$ & $2420.8{\pm}27.4$ \\
D-nest & $224.2{\pm}2.7$ & $227.6{\pm}2.8$ & $262.8{\pm}3.2$ & $374.6{\pm}4.3$ & $2588.0{\pm}30.0$ & $72.7{\pm}0.9$ & $75.0{\pm}0.9$ & $110.6{\pm}1.4$ & $222.4{\pm}2.6$ & $2438.9{\pm}28.0$ \\
D-fuse & $252.4{\pm}3.2$ & $256.1{\pm}3.2$ & $289.7{\pm}3.8$ & $402.3{\pm}5.0$ & $2602.8{\pm}29.8$ & $73.5{\pm}1.0$ & $75.7{\pm}1.0$ & $111.0{\pm}1.5$ & $221.7{\pm}2.6$ & $2416.9{\pm}26.0$ \\
\addlinespace[2pt]
E-concat & $374.5{\pm}7.2$ & $374.3{\pm}6.9$ & $413.7{\pm}7.2$ & $520.4{\pm}7.9$ & $2711.5{\pm}29.4$ & $128.9{\pm}1.5$ & $131.5{\pm}1.7$ & $166.5{\pm}2.1$ & $276.5{\pm}3.4$ & $2469.4{\pm}29.0$ \\
E-nest & $376.0{\pm}6.1$ & $379.5{\pm}6.7$ & $414.6{\pm}7.0$ & $527.5{\pm}8.2$ & $2742.3{\pm}34.9$ & $129.3{\pm}1.6$ & $131.9{\pm}1.8$ & $168.0{\pm}2.0$ & $279.1{\pm}3.3$ & $2492.9{\pm}30.2$ \\
E-fuse & $367.6{\pm}7.2$ & $370.6{\pm}7.1$ & $386.4{\pm}7.0$ & $443.4{\pm}6.4$ & $1539.7{\pm}19.0$ & $127.0{\pm}1.5$ & $128.9{\pm}1.8$ & $145.8{\pm}1.8$ & $201.6{\pm}2.3$ & $1300.1{\pm}15.7$ \\
\addlinespace[2pt]
F-concat & $229.0{\pm}2.8$ & $232.1{\pm}2.9$ & $278.0{\pm}3.6$ & $422.8{\pm}5.1$ & $3307.1{\pm}39.4$ & $73.0{\pm}0.9$ & $76.2{\pm}1.1$ & $121.9{\pm}1.8$ & $266.0{\pm}3.0$ & $3147.5{\pm}36.2$ \\
F-nest & $229.7{\pm}3.0$ & $232.3{\pm}3.0$ & $279.0{\pm}3.8$ & $424.4{\pm}5.1$ & $3323.1{\pm}38.2$ & $73.4{\pm}0.9$ & $76.6{\pm}1.1$ & $122.7{\pm}1.7$ & $269.0{\pm}3.1$ & $3170.6{\pm}37.2$ \\
F-fuse & $224.4{\pm}2.8$ & $226.2{\pm}2.9$ & $244.0{\pm}3.2$ & $300.1{\pm}3.8$ & $1399.5{\pm}17.1$ & $72.2{\pm}0.9$ & $73.6{\pm}1.0$ & $90.9{\pm}1.2$ & $146.4{\pm}1.7$ & $1243.4{\pm}14.3$ \\
\bottomrule
\end{tabular}

	\end{table*}
	
	\begin{table*}[!t]
		\caption{Profiled CPU time outside the component stages in $\mu$s.}
		\label{tab:other-cpu}
		\centering
		\fontsize{8}{9.6}\selectfont
		\setlength{\tabcolsep}{6pt}
\begin{tabular}{@{}l*{10}{r}@{}}
\toprule
& \multicolumn{5}{c}{Sign} & \multicolumn{5}{c}{Verify} \\
\cmidrule(lr){2-6}\cmidrule(l){7-11}
Configuration & 64~B & 1~KiB & 16~KiB & 64~KiB & 1~MiB & 64~B & 1~KiB & 16~KiB & 64~KiB & 1~MiB \\
\midrule
A-concat & 1.6 & 1.7 & 2.6 & 3.9 & 24.0 & 1.2 & 1.2 & 1.7 & 3.1 & 23.0 \\
A-nest & 1.8 & 2.0 & 3.2 & 5.4 & 43.2 & 1.3 & 1.5 & 3.2 & 4.8 & 41.8 \\
A-fuse & 8.5 & 9.5 & 26.8 & 81.0 & 1155.5 & 7.3 & 8.3 & 25.3 & 80.1 & 1153.9 \\
A-weak-nest & 1.6 & 1.7 & 2.3 & 3.8 & 23.4 & 1.3 & 1.2 & 1.7 & 3.5 & 21.7 \\
\addlinespace[2pt]
B-concat & 1.4 & 1.3 & 2.1 & 4.0 & 22.6 & 1.0 & 1.0 & 1.4 & 3.1 & 21.6 \\
B-nest & 1.6 & 1.6 & 2.9 & 5.2 & 41.9 & 1.2 & 1.2 & 1.9 & 5.5 & 40.7 \\
B-fuse & 5.7 & 6.7 & 23.9 & 78.4 & 1154.6 & 4.7 & 5.7 & 22.6 & 77.5 & 1151.1 \\
\addlinespace[2pt]
C-concat & 1.5 & 1.5 & 2.7 & 3.8 & 24.4 & 1.4 & 1.4 & 3.0 & 3.2 & 23.3 \\
C-nest & 1.6 & 1.9 & 3.4 & 5.5 & 39.6 & 1.4 & 1.6 & 3.5 & 4.8 & 40.4 \\
C-fuse & 2.3 & 2.5 & 3.2 & 4.8 & 25.6 & 2.0 & 2.0 & 2.8 & 4.4 & 24.2 \\
\addlinespace[2pt]
D-concat & 1.3 & 1.3 & 1.9 & 3.7 & 22.0 & 1.0 & 1.0 & 1.5 & 3.2 & 21.6 \\
D-nest & 1.3 & 1.4 & 2.4 & 4.8 & 39.8 & 1.1 & 1.1 & 1.8 & 4.5 & 40.5 \\
D-fuse & 1.9 & 1.9 & 2.5 & 4.3 & 22.6 & 2.2 & 2.2 & 2.7 & 4.4 & 23.2 \\
\addlinespace[2pt]
E-concat & 1.6 & 1.6 & 2.3 & 3.5 & 23.5 & 1.3 & 1.3 & 2.1 & 3.2 & 22.7 \\
E-nest & 1.7 & 1.8 & 3.2 & 4.7 & 41.4 & 1.4 & 1.5 & 3.6 & 4.8 & 42.3 \\
E-fuse & 2.4 & 2.4 & 3.1 & 4.6 & 23.6 & 2.0 & 2.0 & 2.7 & 4.4 & 22.9 \\
\addlinespace[2pt]
F-concat & 1.3 & 1.3 & 1.9 & 3.6 & 22.0 & 1.1 & 1.1 & 1.5 & 3.0 & 21.6 \\
F-nest & 1.4 & 1.4 & 2.3 & 4.4 & 40.4 & 1.1 & 1.1 & 2.0 & 5.1 & 40.7 \\
F-fuse & 4.9 & 5.9 & 23.1 & 77.4 & 1149.3 & 4.4 & 5.5 & 22.4 & 76.8 & 1149.1 \\
\bottomrule
\end{tabular}

	\end{table*}
	
	\bibliographystyle{IEEEtran}
	\bibliography{references}

\vfill

\end{document}